\documentclass[aps,prx,twocolumn,superscriptaddress,floatfix]{revtex4-2}

\usepackage{graphicx}
\usepackage{amsmath,amssymb,amsthm,mathtools,bm}
\usepackage{euscript,mathrsfs}
\usepackage{indentfirst}
\usepackage{hyperref}
\usepackage{amsbsy}
\usepackage{wasysym}
\usepackage{cancel}
\usepackage[utf8]{inputenc}
\usepackage[normalem]{ulem}
\usepackage{dcolumn}
\usepackage{bm}
\usepackage[english]{babel}
\usepackage{units}
\usepackage{mathtools}
\hypersetup{colorlinks=true,citecolor={blue},linkcolor={blue},urlcolor={blue}}
\usepackage{empheq}
\usepackage{mathrsfs}
\usepackage{soul}
\usepackage{textcomp}
\usepackage{placeins}
\usepackage[dvipsnames]{xcolor}
\usepackage[T1]{fontenc}
\setstcolor{red}
\usepackage{verbatim}
\usepackage{makecell}
\DeclareMathOperator{\re}{Re}
\DeclareMathOperator{\im}{Im}
\newif\ifdraftnotes
\draftnotestrue

\begin{document}
\begingroup
\title{Causal Speed Limit, Self-Coherence and Locking Time of a Polariton Graph Simulator}

\author{D. Aristov}
\affiliation{Skolkovo Institute of Science and Technology, Territory of innovation center ``Skolkovo'', Bolshoy Boulevard 30, bld. 1, 121205 Moscow, Russia}

\author{A. Alexandrov}
\affiliation{Steklov Mathematical Institute of Russian Academy of Sciences, Moscow 119333, Russia}
\affiliation{Laboratory of Complex Networks, Center for Neurophysics and Neuromorphic Technologies, Moscow, Russia}

\author{P.~G.~Lagoudakis}
\affiliation{Skolkovo Institute of Science and Technology, Territory of innovation center ``Skolkovo'', Bolshoy Boulevard 30, bld. 1, 121205 Moscow, Russia}

\date{\today}

\begin{abstract}
Networks of coupled polariton condensates emulate the classical XY model, but their computational speed---the analogue of the time-to-solution used to benchmark Ising machines---has not been resolved experimentally. Using time-resolved homodyne and heterodyne interferometry we separate three timescales that are usually conflated: local condensate formation, ballistic transit of phase information, and collective phase locking of the graph. In a dyad, the synchronization delay is a non-monotonic function of separation and peaks near coupling zeros, where ferromagnetic and antiferromagnetic modes compete at the onset of condensation. Two-dimensional generalized Gross--Pitaevskii simulations reproduce this behaviour, and a reduction to delay-coupled Stuart--Landau oscillators yields the locking time in closed form via the Lambert $W$ function, scaling inversely with the effective coupling. Extending to triangles and chains, we find that geometry and connectivity set how delays accumulate: an equilateral triangle locks faster than a dyad, whereas displacing one vertex by less than ten per cent of the lattice constant halves the advantage---an ordering opposite to that of degree-normalized Kuramoto models, showing that gain-mediated couplings accumulate rather than average over inputs. Coherently seeding a single node images phase information traversing the graph ballistically at $2.8 \pm 0.3\,\mu\mathrm{m}\,\mathrm{ps}^{-1}$, the causal speed limit of the simulator, while collective mode selection sets a time-to-solution up to an order of magnitude longer. In chains and triangular lattices of up to 81 condensates, graph-wide locking times do not compound linearly with network size and remain below $150\,\mathrm{ps}$. These results establish practical ways to check solution speed and construct fast-operating polariton graphs.
\end{abstract}

\maketitle
\raggedbottom
\section{Introduction}
\label{sec:introduction}

Networks of coupled nonlinear oscillators offer a physical route to analogue computation: interactions between nodes encode a cost function, and the collective state the network relaxes to represents a candidate solution~\cite{Mohseni2022}. Realizations range from time-multiplexed optical parametric oscillators~\cite{McMahon2016,Inagaki2016,Honjo2021} and laser arrays~\cite{Nixon2013} to lattices of exciton--polariton condensates~\cite{Berloff2017,LagoudakisBerloff2017,Kavokin2022}. Polariton condensates are attractive for this purpose because they combine optical reconfigurability, strong nonlinearity and picosecond driven--dissipative dynamics~\cite{Kavokin2022,Kasprzak2006,Deng2010}. Spatially separated condensates can be arranged into programmable graphs whose relative phases emulate continuous spins, providing implementations of the classical XY Hamiltonian and demonstrations of optimization in coherent networks~\cite{Berloff2017,LagoudakisBerloff2017,Kalinin2018,Harrison2022,Alyatkin2024,KalininPRL2018,Kalinin2020}, with recent extensions to tailored~\cite{Alyatkin2025} and mirror-mediated long-range couplings~\cite{Liang2025,smirnov2026coherence}.

These studies have assessed the \emph{state} the network reaches. Its value as a computing device, however, is set equally by \emph{how fast} that state is established. For Ising machines the accepted figure of merit is the time-to-solution, which combines the anneal time with the success probability of a single run and is the quantity used to compare platforms~\cite{Mohseni2022,Hamerly2019}. For polariton graphs the corresponding quantity has been argued from theory to be of order $100$~ps and independent of network size~\cite{Cao2025}, but it has not been measured directly, and the physical processes that compose it have not been separated. This matters because a polariton graph is intrinsically a network of \emph{delay-coupled} oscillators: under non-resonant excitation each pump spot sustains a localized condensate whose ballistic outflow~\cite{Wouters2008,Wertz2012} mediates the coupling, and because the mediating polaritons travel at a finite group velocity, the effective coupling between nodes is retarded by the transit time~\cite{Topfer2020,Lang1980,Yeung1999}. Time delays are known to reshape both the attractors of an oscillator network and the routes toward them~\cite{Yeung1999,Earl2003,Selivanov2012,d2010amplitude}, and the magnitude and phase of the coupling depend on separation, outflow wavevector and gain distribution, selecting ferromagnetic, antiferromagnetic or more complex collective modes~\cite{Berloff2017,Topfer2020,Alyatkin2020,Alyatkin2021}. The time to a stable phase configuration is therefore not fixed by propagation distance alone. Reservoir relaxation, nonlinear frequency shifts and competition between nearly degenerate spatial modes---the same bottleneck that limits parametric-oscillator Ising machines near threshold~\cite{Strinati2021}---can all postpone the selection of a reproducible relative phase.

Experimentally, the emergence of coherence in polariton lattices~\cite{Ohadi2018,Topfer2021}, the time-resolved locking of a condensate pair~\cite{Christmann2014} and the delay-coupled phase diagram of dyads~\cite{Topfer2020,Harrison2020} have been mapped. Yet measurements based on time-integrated emission or on the final collective state do not distinguish three timescales that are routinely conflated: the formation time of each local condensate, the ballistic transit time of a phase perturbation between nodes, and the time at which two condensates acquire \emph{mutual} coherence. When nearly degenerate modes compete, individually coherent condensates can remain mutually incoherent long after their outflows first overlap. Graph geometry adds a further layer: multiple propagation paths and delayed feedback can either accelerate mode selection, when symmetric neighbours supply mutually consistent inputs, or broaden the competing mode spectrum and introduce successive locking steps, when they do not. How synchronization time depends on connectivity and symmetry is a classic question for oscillator networks~\cite{Pecora1998,Arenas2008,Rodrigues2016,so2008synchronization,nazerian2024efficiency,leefmans2024topological}, but for gain-mediated, delay-coupled condensates it has not been tested, and the Kuramoto-type normalizations used to reason about it~\cite{Sakaguchi1986} need not apply.

Here we resolve these processes using time-resolved interferometry on polariton dyads, triangular cells, linear chains and triangular lattices. Homodyne measurements give the local condensation time $T_c$; heterodyne measurements give the time $T_{ij}$ at which condensates $i$ and $j$ become mutually coherent. Their difference,
\begin{equation}
    \Delta_{ij} = T_{ij} - T_c ,
    \label{eq:delta}
\end{equation}
isolates the synchronization delay from the formation dynamics of the individual condensates. Three results follow. First, in dyads $\Delta_{ij}$ is a non-monotonic function of separation and increases sharply where ferromagnetic and antiferromagnetic modes compete at the onset of condensation; two-dimensional generalized Gross--Pitaevskii simulations reproduce this behaviour, and a reduction to first, two-mode, and then delay-coupled Stuart--Landau oscillators gives the locking time in closed form via the Lambert $W$ function, scaling inversely with the effective coupling. Second, in triangles and chains the delay is controlled by both connectivity and symmetry: an equilateral triangle locks faster than a dyad, while displacing one vertex by less than ten per cent of the lattice constant reduces the advantage, an ordering opposite to that predicted by degree-normalized Kuramoto models and one that reveals gain-mediated couplings accumulating rather than averaging over inputs. Third, by resonantly seeding the phase of one node against a stabilized interferometric reference, we image a phase perturbation travelling through the graph ballistically at $v_g = 2.8 \pm 0.3\,\mu\mathrm{m\,ps^{-1}}$, the polariton group velocity, and observe its delayed, pendulum-like return through a chain. Ballistic transport thus sets the causal speed limit for information transfer in a polariton simulator, whereas the time to a stable computational state is set by collective mode selection and can exceed the transit time by an order of magnitude. Extending the measurements to chains and lattices of up to $81$ condensates, we find that these delays do not compound with network size and remain below $150$~ps, providing a direct experimental test of the size-independence predicted in Ref.~\cite{Cao2025}. Together, these results separate communication speed from time-to-solution in a polariton graph, in analogy with the distinction between round-trip time and anneal time in coherent Ising machines~\cite{Mohseni2022,Inagaki2016,Honjo2021}, and yield concrete design rules---operating away from coupling zeros, with mode-reinforcing geometries---for fast analogue computation with driven--dissipative bosonic networks.

\section{Experimental platform and measurement protocol}
\label{sec:experiment}

The experiments were performed on a planar, strain-compensated $2\lambda$ GaAs microcavity with In$_{0.08}$Ga$_{0.92}$As quantum wells~\cite{Cilibrizzi2014} ($Q \simeq 1.2 \times 10^{4}$, Rabi splitting $\approx 8$~meV, detuning $\approx -2.5$~meV, polariton lifetime $\approx 5.5$~ps) held at $\approx 10$~K in an open-cycle helium cryostat; sample, optics and data-reduction details are given in the Supplemental Material (SM)~\cite{SM}, Sec.~S2. Under non-resonant excitation each pump spot sustains a localized excitonic reservoir that feeds a condensate whose outflow expands ballistically at the group velocity~\cite{Wouters2008,Wertz2012}, with an outflow wavevector $k_\parallel \simeq 2\,\mu\mathrm{m}^{-1}$. Condensate graphs were imprinted by shaping a non-resonant 150 fs pulsed pump at 783.5~nm into arrays of Gaussian spots with a spatial light modulator, focused through an objective of numerical aperture 0.42, and the reflected real- or momentum-space photoluminescence (PL) was projected onto a streak camera (SM Sec.~S2). Because the condensation threshold depends on both graph geometry and separation, $P_{\mathrm{thr}}$ was determined independently for every structure, and geometries are compared at fixed normalized power $P/P_{\mathrm{thr}}$.

Time-resolved first-order coherence was measured with a Michelson interferometer in which a retroreflector inverts the real-space image, so that a given condensate can be overlapped either with itself (\emph{homodyne} configuration) or with a selected neighbour (\emph{heterodyne} configuration). The former measures local self-coherence; the latter measures the mutual coherence between two nodes. Scanning the relative path length and fitting the fringes at each position and time yields the first-order coherence $g_1(x,t)$ and relative phase $\theta(x,t)$ (SM Sec.~S2). Because the measurement averages over many excitation pulses, $g_1$ quantifies the \emph{shot-to-shot reproducibility} of the phase relation: a pair of condensates that lock to a different relative phase on each pulse yields $g_1 \approx 0$, which is precisely the signature of mode competition we seek to time.

Coherence was assigned only when fringes with a consistent period and phase persisted over ten consecutive temporal bins (2~ps). We denote the first such time in a homodyne measurement by $T_{ii}$ and in a heterodyne measurement by $T_{ij}$. For uniformly pumped arrays $T_{ii} \simeq T_{jj} \simeq T_c$, and Eq.~(\ref{eq:delta}) removes the local condensation dynamics from the graph-locking time. The 2~ps persistence criterion is comparable to the nearest-neighbour transit time $l_c/v_g$ for $l_c = 5.6\,\mu$m, so the method resolves locking delays down to the ballistic limit while rejecting transient fringes produced by a single passing wavefront. Uncertainties on $T_{ij}$ combine the interval over which the first stable fringes can be assigned with the spread across independent repetitions (SM Sec.~S2). We note that the interferometric onset $T_c$ precedes the threshold time obtained by extrapolating the nonlinear rise of the PL intensity (SM Sec.~S3), so an intensity-based criterion would systematically overestimate the condensation time.

The phase-seeding measurements (Fig.~\ref{fig3}) used a distinct configuration in which the graph was first brought to a condensed steady state under continuous-wave non-resonant pumping and a phase was then imposed on one node by a weak ($<0.01\,P_{\mathrm{thr}}$), spectrally matched resonant pulse. Part of the same pulse served as a delayed interferometric reference in an actively stabilized long-arm interferometer, so that only the component of the condensate field that retains the seeded phase interferes reproducibly; here the transmitted PL was collected. Scanning the seed--reference delay therefore reconstructs, node by node, the fraction of the field carrying the imposed phase as it propagates through the graph, and time-gated detection yields the propagation velocity (SM Secs.~S6 and~S7).
\section{Synchronization and phase-transport dynamics}
\label{sec:results}

\subsection{Ballistic propagation and collective locking}

Figure~\ref{fig0} summarizes the two dynamical scales addressed in this work. Once a condensate becomes coherent, its outflow expands ballistically at the group velocity $v_g$~\cite{Wertz2012}. For the lattice constant used in the main comparison, $l_c = 5.6\,\mu$m, the measured $v_g = 2.8\,\mu\mathrm{m\,ps^{-1}}$ gives a nearest-neighbour transit time $l_c/v_g \simeq 2$~ps. The observed graph-locking times are substantially longer: the ideal triangular cell establishes mutual coherence $\approx 8$~ps after local condensation, the dyad after $\approx 20$~ps, and the linear triad and five-node chain only after successive delays extending to $30$--$50$~ps. The ballistic light cone therefore supplies a causal lower bound on the locking time but does not determine when the graph reaches a reproducible phase configuration. The latter additionally requires amplification of the exchanged field by stimulated scattering at the receiving node~\cite{Kalinin2018,Wertz2012} and selection among the collective modes supported by the complete graph. 

\begin{figure}
    \centering
    \includegraphics[width = \linewidth]{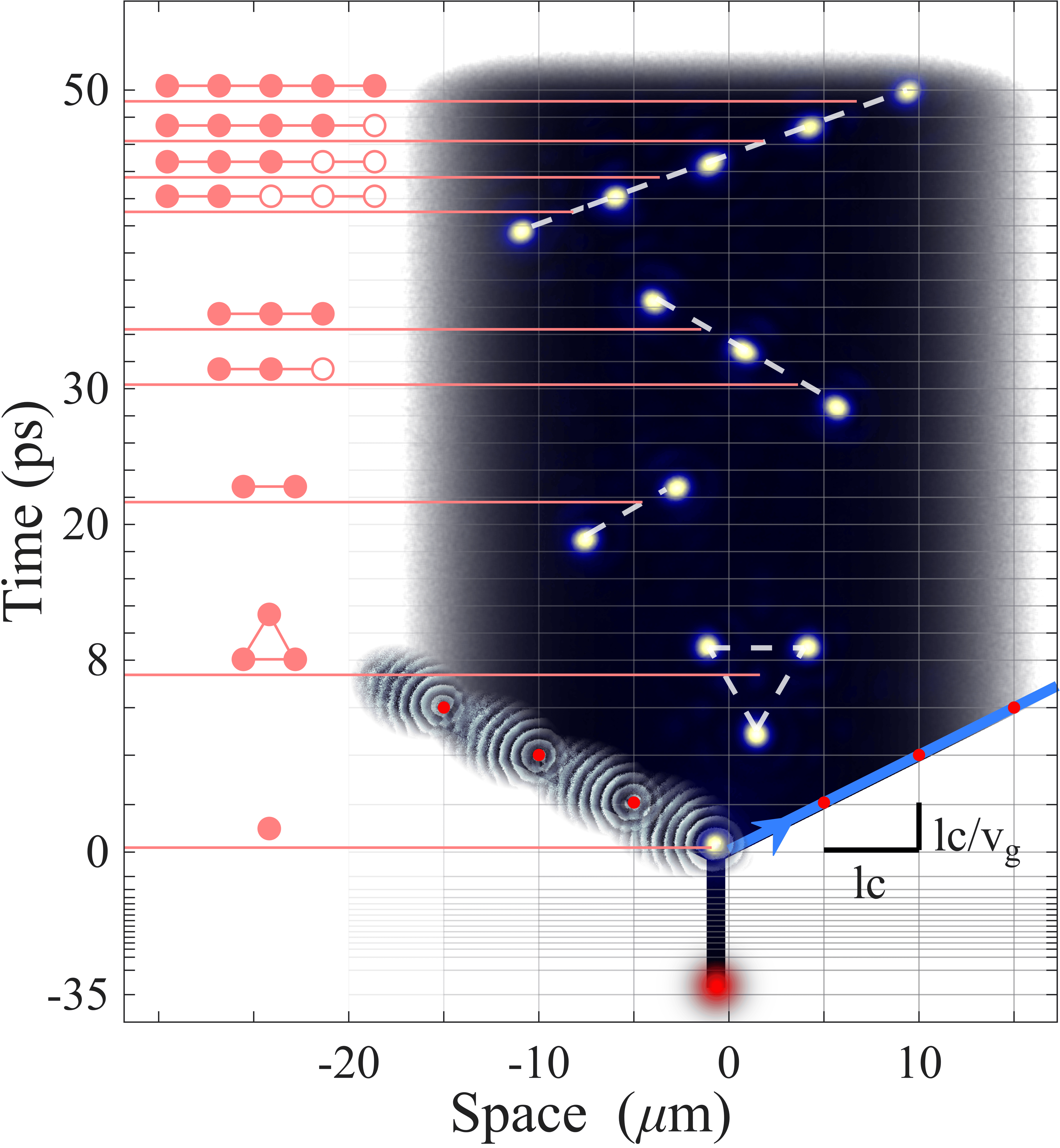}
    \caption{Space--time comparison of ballistic phase propagation and graph synchronization. The background shows the time-resolved real-space photoluminescence emitted following non-resonant excitation, with the expanding wavefronts and blue trajectory illustrating propagation at the polariton group velocity $v_g$. The black bracket defines one lattice constant $l_c$ and the corresponding ballistic transit time $l_c/v_g$. Bright nodes connected by white dashed lines are schematic overlays representing the different graph geometries at their measured coherence-formation times. Pink horizontal lines mark the measured times for an isolated condensate, an ideal triangular cell, a dyad, a linear triad, and a five-node chain. In the schematics at left, filled circles denote condensates that have established mutual coherence by the indicated time, whereas open circles remain unsynchronized. Here, $l_c=5.6\,\mu\mathrm{m}$ and $v_g=2.8\,\mu\mathrm{m\,ps^{-1}}$.}
    \label{fig0}
\end{figure}

\subsection{Mode competition in a polariton dyad}

A dyad isolates the elementary coupling event~\cite{Topfer2020,Christmann2014}. With an outflow wavevector $k_\parallel \simeq 2\,\mu\mathrm{m}^{-1}$, the phase accumulated between pump spots varies by several radians over the explored separation range, and the coupled condensates alternate between even-parity (ferromagnetic) and odd-parity (antiferromagnetic) modes as $d$ is varied~\cite{Ohadi2016,Topfer2020}. Because the polariton linewidth is finite, adjacent modes overlap over restricted intervals of separation. Pulsed excitation adds a temporal sweep: depletion of the excitonic reservoir reduces the interaction-induced blueshift and contracts the momentum-space ring~\cite{Wouters2008}, so the preferred wavevector and coupling phase evolve during each realization. When two modes are simultaneously supported at the onset of condensation, their competition reduces the emitted intensity and prevents a reproducible relative phase from appearing in the multi-shot interferogram---the same bottleneck that limits coupled parametric oscillators near threshold~\cite{Strinati2021}, and a direct manifestation of the shot-to-shot mode selection known from single-shot condensation experiments~\cite{Estrecho2018}.

\begin{figure}
    \centering
    \includegraphics[width = \linewidth]{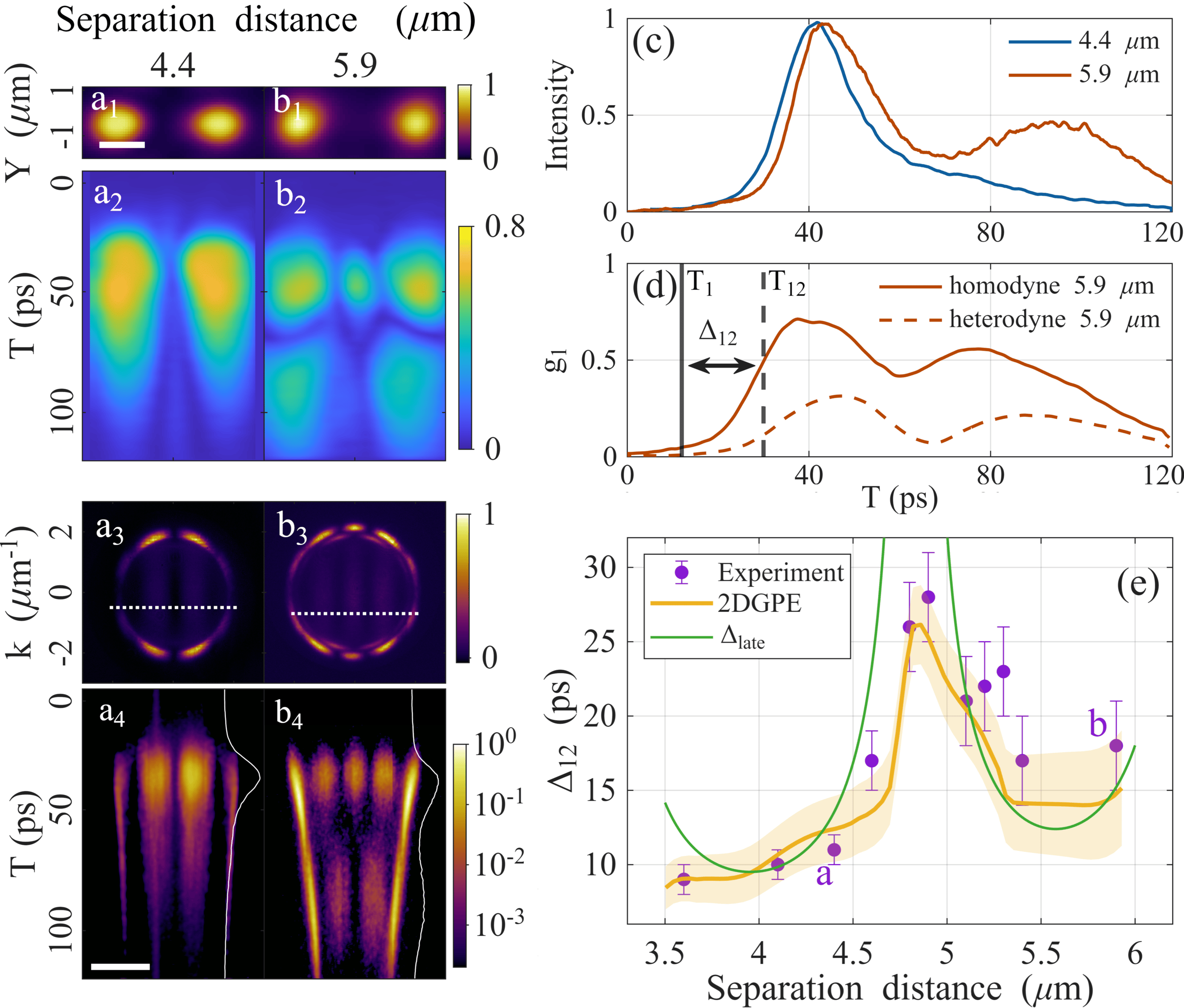}
    \caption{Synchronization delay in a polariton dyad. For separations of $4.4\,\mu\mathrm{m}$ (a) and $5.9\,\mu\mathrm{m}$ (b), subpanels 1--4 show the real-space photoluminescence (PL), time-resolved real-space first-order coherence $g_1$, momentum-space PL, and time-resolved momentum-space PL, respectively. The white dotted lines in (a$_3$,b$_3$) mark the momentum-space slices selected for streak-camera imaging; the white profiles in (a$_4$,b$_4$) are plotted in (c). (c) Normalized PL intensity as a function of time for the two separations. (d) Homodyne (solid) and heterodyne (dashed) coherence for the $5.9\,\mu\mathrm{m}$ dyad. The single-condensate coherence time $T_1$ and mutual-coherence time $T_{12}$ define the synchronization delay $\Delta_{12}=T_{12}-T_1$. (e) Measured $\Delta_{12}$ as a function of separation (violet points), compared with two-dimensional generalized Gross--Pitaevskii simulations (yellow curve and shaded range) and the reduced Stuart--Landau model (Model 3 in SM) (green). Labels a and b identify the two examples shown in the other panels. The real- and momentum-space scale bars represent $2\,\mu\mathrm{m}$ and $2\,\mu\mathrm{m}^{-1}$, respectively.}
    \label{fig1}
\end{figure}
Figure~\ref{fig1} compares dyads with separations of 4.4 and 5.9~$\mu$m. In both cases the condensates become locally coherent before a stable heterodyne signal develops: in Fig.~\ref{fig1}(d) the homodyne onset $T_1$ precedes the mutual-coherence time $T_{12}$. The delay is not a monotonic function of distance. Figure~\ref{fig1}(e) shows a broad increase from $\approx 9$~ps at the smallest separations to a pronounced maximum of $26$--$28$~ps near $d = 4.8$--$4.9\,\mu$m, followed by a partial recovery at larger $d$. The maximum coincides with the transition between the first antiferromagnetic and ferromagnetic branches, where the effective coupling passes through zero and both modes are supported at the start of condensation. By contrast, mode changes encountered only after a stable phase relation has formed---as the reservoir depletes and the ring contracts---have a much smaller influence on the measured onset time, because a locked state, once established, is protected by the same stimulated amplification that created it. The two-dimensional generalized Gross--Pitaevskii (GGPE) calculation (SM Sec.~S1) reproduces both the position and the rounding of the experimental maximum; its parameters are those of previous work on the same platform, with the reservoir rates adjusted once to reproduce the measured single-condensate outflow wavevector and condensation delay, and are then held fixed for all geometries.

\subsection{Analytical model for dyad synchronization}

For well-localized condensates the GGPE reduces to a pair of coupled oscillators,
\begin{equation}
\label{eq.simplemt}
    \dot{c}_i=H_{ii}c_i+H_{ji}c_j,
\end{equation}
where definition of self $H_{ii}$ and cross $H_{ji}$ may be defined by either full set of overlap integrals (see Model 1 in SM Sec.~S5.1) or approximate periodic coupling (see Models 2 and Model 3 in SM Sec.~S5.1). The latter approximation allows presentation as Stuart--Landau oscillators~\cite{Harrison2020,Lang1980,Selivanov2012} with time-delayed interaction (SM Sec.~S5.1 and~\cite{d2010amplitude}),
\begin{multline}
    \dot{c}_i = (\eta - i\nu)\,c_i - (\mu - i\beta)\,|c_i|^2 c_i + \\ + J(k,d)\,e^{i[\theta(k,d) - \omega_0\tau_g]}\,c_j(t - \tau_g), 
    \label{eq:SL}
\end{multline}
where $\eta = (RWn_I^{(i)}(t)/\Gamma_A - \gamma_{eff})/2 $ is the linear gain, $\mu = U_0R^2Wn_I^{(i)}(t)/(2\Gamma_A^2) > 0$ its saturation, $\nu = T_{ii} + Gn_I^{(i)}\,(W/\Gamma_A + 1)$ the linear frequency, $\beta = U_0\,[GRWn_I^{(i)}/\Gamma_A^2 - \alpha]$ the nonlinear frequency shift, $T_{ii}$ the kinetic energy contribution to frequency, $U_0=\int|\varphi(r)|^4d^2r$ and $J(k,d)=A_0|H_0^{(1)}(\theta(k,d))|$, $\theta(k,d)=k^2/l \log(\cosh(ld/k))$ and $\tau = d/v_g$ the coupling amplitude, coupling phase and transit delay; all remaining parameters are defined directly from the GGPE (SM Secs.~S1 and~S5.1). The reduction is quantitatively controlled when the inter-site overlap is small, the reservoir can be eliminated adiabatically and the propagation is narrow-band enough to be represented by a single delay; these conditions are stated explicitly in SM Sec.~S5.1. The resulting dynamics is governed by coupled Stuart--Landau oscillators (which is the normal form of Hopf bifurcation) with delay. This system is the polariton analogue of the Lang--Kobayashi description of lasers with delayed feedback~\cite{Lang1980}.

For two identical locked sites the symmetry-allowed states are $c_1 = A e^{-i\Omega t}$, $c_2 = s A e^{-i\Omega t}$ with parity $s = \pm 1$ (in-phase/antiphase). Regardless of method to define coupling between spots, it can be shown that as long as one can write dynamical equations in form of Eq.\ref{eq.simplemt}, delay to the formation of mutual coherence $g_1^*$ should satisfy
\begin{equation}
    \left|\int_0^\Delta\operatorname{Re}H_{21}(s)\,ds\right|
    =\frac12\operatorname{arctanh}(g^\star).
\end{equation}
In case of constant coupling coefficient and taking into account finite travel time before interaction starts equation simplifies to
\begin{equation}
\label{eq.Delta_atanmt}
    {
    \Delta=\tau+\frac{\operatorname{atanh}(g^\star)}
                  {2\lvert\operatorname{Re}H_{21}\rvert}.
    }
\end{equation}
Here $\tau=d/v_g$. Formula inversely scales with coupling strength and diverges at the coupling zeros where the system crosses from one parity to the other. At later times and higher values of $g_1$, one can apply perturbation theory analysis to describe coherence formation. Introducing the total phase sampled by the locked oscillator, $\Phi(\Omega, d) = \theta(k,d) + (\Omega-\omega_0)\tau(d)$, Eq.~(\ref{eq:SL}) gives
\begin{equation}
    A^2 = \frac{\eta + sJ\cos\Phi}{\mu}, \qquad \Omega = \nu - \beta A^2 - sJ\sin\Phi .
    \label{eq:locked}
\end{equation}
Writing perturbations in the parity-aligned rotating frame, $c_i(t) = \sigma_i e^{-i\Omega t}[A + u_i(t)]$ with $\sigma_1 = 1$, $\sigma_2 = s$, and using ansatz $u \propto e^{\Lambda t}$ for modes, the characteristic equation for the transverse perturbations separates into phase and amplitude branches whose roots are given by the Lambert $W$-function~\cite{Corless1996,Asl2003},
\begin{align}
    \Lambda^{(\mathrm{ph})}_n &= -P + \frac{1}{\tau}\,W_n\!\left(-P\tau\,e^{P\tau}\right),
    \label{eq:lambda_ph} \\
    \Lambda^{(\mathrm{amp})}_n &= -(2\mu A^2 + P) + \frac{1}{\tau}\,W_n\!\left[-P\tau\,e^{(2\mu A^2 + P)\tau}\right],
    \label{eq:lambda_amp}
\end{align}
with $P \equiv sJ\cos\Phi$ and $W_n$ the $n$-th branch, defined by $W_n(z)e^{W_n(z)} = z$. Let $\Lambda_*$ be the transverse root with the largest real part, then the locked state is transversely stable when $\mathrm{Re}\,\Lambda_* < 0$, and its asymptotic synchronization time-scale is $\; t_{\mathrm{sync}} = -\frac{1}{\mathrm{Re}\,\Lambda_*} \;$. Using it one can calculate first hitting time to reach $g_*$ starting from initial $g^*$  and sum with  \ref{eq.Delta_atanmt} to obtain full time to reach set $g_*$
\begin{equation}
    \Delta _{late}=\tau+t_e+t_{late}\approx \frac{d}{v_g} + \frac{\operatorname{atanh}(g^*)}{2|\operatorname{Re} H_{21}|}+\frac{t_{\text{sync}}}{2}\ln\frac{1-g^*}{1-g_*}.
    \label{eq:tsync}
\end{equation}
Together eq.~\eqref{eq:tsync} and eq.~\eqref{eq.Delta_atanmt} provide a comprehensive estimate for coherence formation timescale, capturing both early time dynamics and later time evolution, close to high $g_1$ values.
 
\begin{figure}
    \centering
    \includegraphics[width = \linewidth]{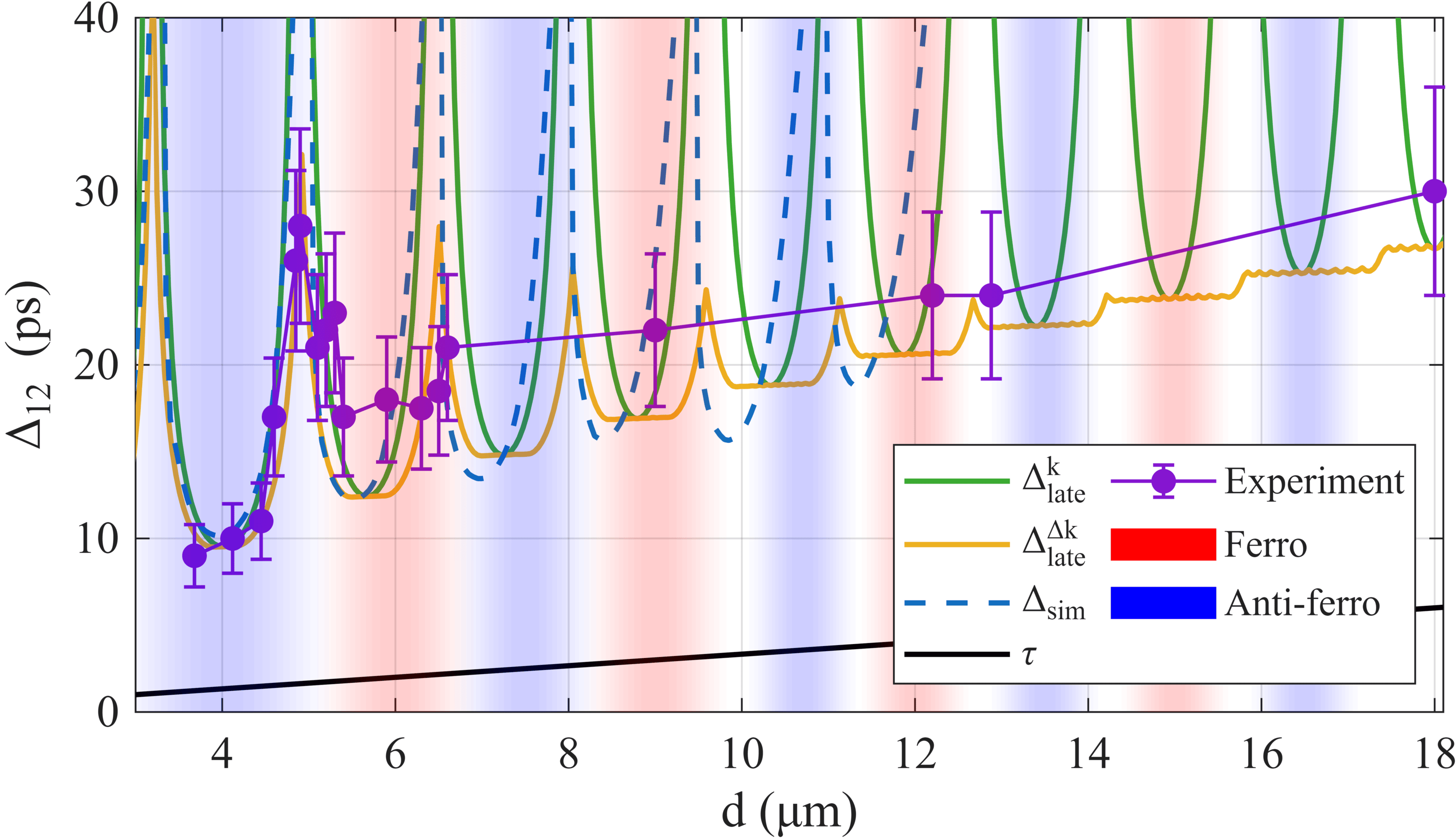}
    \caption{Synchronization delay for polariton dyads of different separation. Experimental $\Delta_{12}$ (violet circles) compared with Eq.~(\ref{eq:tsync}) $\Delta_{late}^k$ evaluated with the full coupling phase (green line) and constant k-vector of 2.05 $\mu m^{-1}$ - at the onset of condensation, same value after averaging over the finite momentum spread $\Delta k=10\%$ (yellow line); $\Delta_{sim}$ extracted from SL simulation (blue dash line) (Model 3 in SM); the ballistic transit time $\tau=d/v_g(d)$ (black line). Semi-transparent columns indicate separations at which even (red) and odd (blue) parity modes are observed experimentally.}
    \label{fig25}
\end{figure}
Figure~\ref{fig25} compares Eq.~(\ref{eq:tsync}) with the measured $\Delta_{12}$ over $3.5$--$18\,\mu$m. The bare model (green) predicts a sequence of sharp divergences at every coupling zero. Experimentally, the divergences beyond $d \approx 8\,\mu$m are strongly suppressed and $\Delta_{12}$ rises smoothly to $\approx 30$~ps at $18\,\mu$m. Two effects account for this. First, the finite momentum spread $\Delta k$ of the outflow averages $\Phi$ over a range of transit phases; convolving Eq.~(\ref{eq:tsync}) with the measured $\Delta k$ (yellow) removes the divergences at large $d$, where $d\,\Delta k$ exceeds $\pi/2$, while preserving the first peak. Second, stochastic reservoir fluctuations, disorder and the finite temporal resolution round the remaining structure. The simulation of SL model (blue) tracks the measured minima and maxima, and the transit time $\tau = d/v_g$ (black) lies a factor of $3$--$7$ below the data throughout. The comparison therefore rules out a description in which $\Delta_{12}$ is set by the geometric transit time alone, and identifies the inverse effective coupling within the gain regions, corrected for finite $\Delta k$, as the controlling quantity. In this comparison the coupling $H_{21}$ is taken in the form of \ref{eq:SL} with amplitude fit to the value of full evaluated overlap integral family $A_0=0.16$ ps$^{-1}$ (see SM, S5.3) additional spatial loss not captures by two-mode static description is introduced by $\gamma_{eff}=3\gamma$; no other quantity is adjusted compared to bare 2DGPE.

\subsection{Graph symmetry and connectivity}

We next keep the nearest-neighbour distance fixed at $d = 5.6\,\mu$m and vary the graph surrounding a selected pair. Figure~\ref{fig2} compares an ideal triangular cell, two slightly distorted triangles, a dyad, and chains of three and five condensates. The ideal triangle is the fastest configuration, with $\Delta_{ij} \approx 6$--$8$~ps at all three near-threshold pump powers. Moving one vertex by only $\epsilon_x = 0.5\,\mu$m or $\epsilon_y = 0.3\,\mu$m increases the delay to $\approx 12$~ps while leaving the real- and momentum-space mode patterns largely intact. Removing the third condensate to form a dyad increases the delay to $\approx 20$~ps. In chains, successive pairs experience inequivalent environments and additional collective modes, and the time to establish coherence across the full five-node chain reaches $40$--$50$~ps. Experiment and GGPE simulation show the same ordering at all three powers: a symmetric third neighbour accelerates mode selection, whereas inequivalent neighbours impede the formation of a unique phase. Graph expansion can thus either accelerate or slow synchronization, depending on whether the added connectivity reinforces one collective mode or introduces competing ones.

Linearization at vicinity of the locked state (SM Sec.~S5.5) demonstrates that the weighted graph Laplacian determines the relaxation of small phase deviations. This weighted Laplacian is built from the effective real couplings $\kappa_{ij} = \mathrm{Re}\,\tilde{H}_{ij}$, each retarded by the transit time $\tau = d/v_g$~\cite{Pecora1998,Arenas2008}. The slowest eigenmode determines the graph locking time. For instance, for a $n$-regular graph with uniform coupling $\kappa$ and the adjacency matrix eigenvalue $a_m$ near the plateau ($\mathrm{Im}\,\tilde{H}_{ij}\approx0$) , the locking time can be estimated as
\begin{equation}
    \Delta^{1N}_{late} \approx  \frac{c}{\,n\kappa - \tau^{-1}\,\text{Re}\,W_0\!\left(\kappa a_m \tau\, e^{n\kappa\tau}\right)},
    \label{eq:graph}
\end{equation}
where $c $ converts the $e$-folding time of the slowest mode into the time for the ensemble spread of the relative phase to decay from the boundary of the linear regime (SM Sec.~S5.5);  $c = \mathrm{1.7}$ is fixed once, from the dyad at $P/P_{\mathrm{thr}} = 1.05$, and then held constant for all other geometries and powers. For the antisymmetric mode of the dyad and of the ideal triangle, $a_m = -1$. For arbitrary graphs the slowest mode is computed numerically from the full matrix determinant equation $\kappa_{ij}$ (SM Sec.~S5.5). The resulting predictions (green stars in Fig.~\ref{fig2}) reproduce the measured ordering triangle $<$ distorted triangle $<$ dyad $<$ triad $<$ chain.

The developed approach can be applied for the case of general graph with $N$ nodes. In this case, linear stability analysis gives system of $N$ equations and characteristic time-scales can be estimated with the help of Gershgorin theorem~\cite{choe2010controlling}. If the system of Stuart-Landau oscillators can be approximated by the mean-field dynamics with time-delay, then the Penrose method can be used to extract time-scales, see~\cite{shu2026timedelay} for delayed version and~\cite{Chiba2019P1,Chiba2019P2,medvedev2022chimeras} for intro to the method.

\paragraph*{Comparison with Kuramoto-type normalization.}
The ordering in Fig.~\ref{fig2} is opposite to that expected from the conventional Kuramoto description of oscillator networks~\cite{Sakaguchi1986,Rodrigues2016}, in which the input to each node is normalized by its degree (or by $N$), so that adding a symmetric neighbour leaves the per-node coupling unchanged and cannot shorten the locking time. In a polariton graph the coupling is mediated by ballistic outflow that is amplified by stimulated scattering at the receiving node~\cite{Kalinin2018,Wertz2012}; inputs arriving with the same phase add coherently in the gain region and the effective coupling grows with the number of mode-consistent neighbours. Equation~(\ref{eq:graph}) captures this through the factor $n\kappa$: for the dyad ($n = 1$) and the ideal triangle ($n = 2$, $a_m = -1$), the triangle's transverse relaxation rate is larger by a factor of $\approx 1.5$ at fixed $\kappa$, in partial agreement with the measured $\approx 2.5$-fold reduction of $\Delta_{ij}$. The measurement thus discriminates between accumulating and averaging couplings, and establishes that polariton graphs belong to the former class.

The spectral picture also sets the scale of the distortion sensitivity. Displacing one vertex by $\epsilon$ changes the phase of the two affected bonds by $\delta\beta \approx k_\parallel\epsilon \simeq 0.6$--$1$~rad and reduces their real couplings by $\cos\delta\beta$. The measured slowdown from $\approx 7$ to $\approx 12$~ps corresponds to $\delta\beta \simeq 0.9$~rad, consistent with $k_\parallel\epsilon$ for $\epsilon = 0.5\,\mu$m. It is $k_\parallel\epsilon$, not $\epsilon/d$, that must remain small, which is why a displacement of less than ten per cent of the lattice constant suffices to remove the symmetric advantage. This sets a concrete tolerance for pump-pattern fidelity in larger arrays: bond phases must be controlled to a fraction of a radian, i.e.\ spot positions to $\lesssim 0.2\,\mu$m for the present $k_\parallel$.

\begin{figure}
    \centering
    \includegraphics[width = \linewidth]{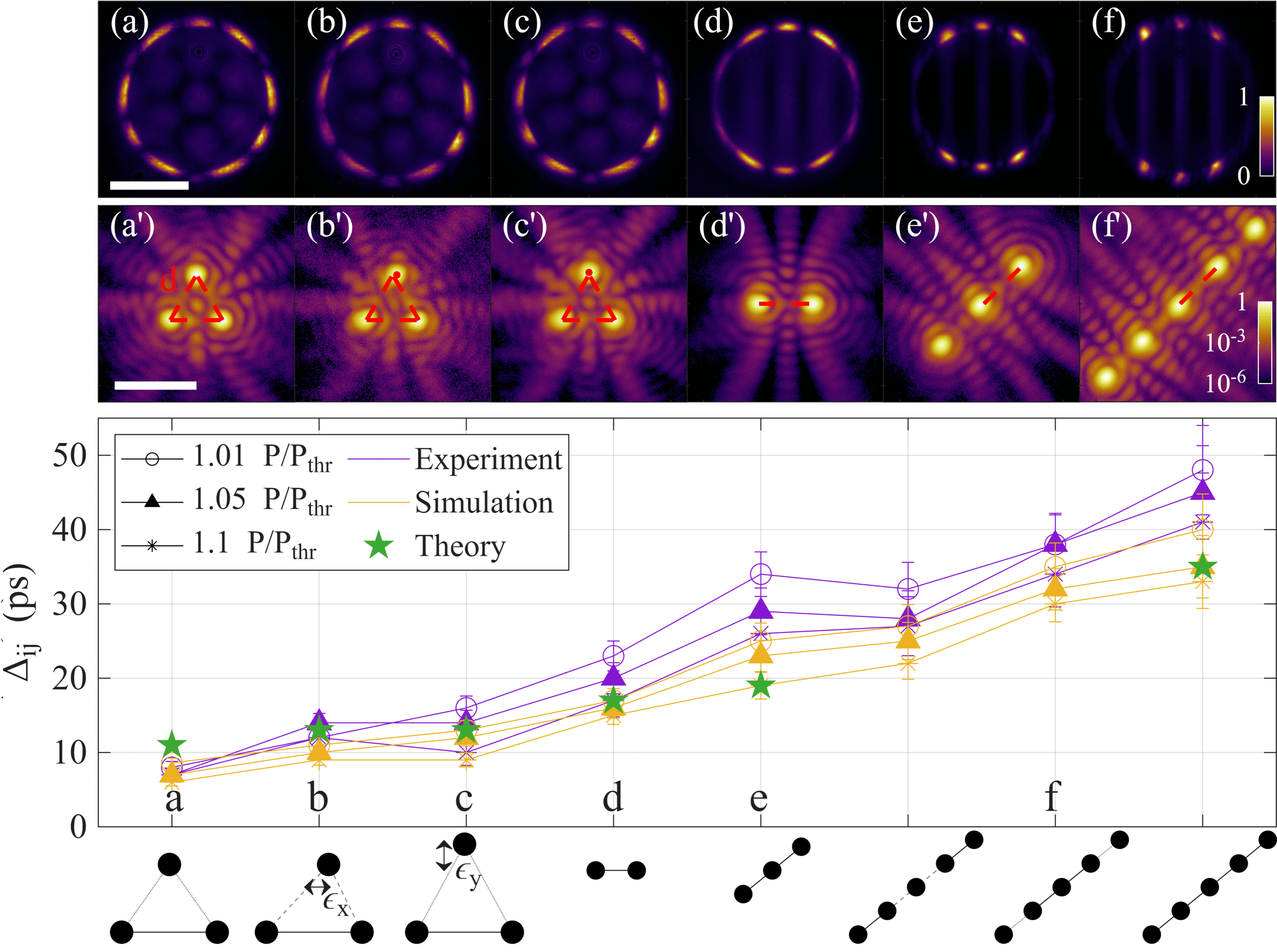}
    \caption{Synchronization delay for different polariton-graph geometries. Normalized momentum-space PL (a--f) and the corresponding real-space PL (a$'$--f$'$) are shown for an ideal triangular cell (a), triangular cells deformed by $\epsilon_x=0.5\,\mu\mathrm{m}$ (b) or $\epsilon_y=0.3\,\mu\mathrm{m}$ (c), a dyad (d), and linear chains of three (e) and five (f) condensates. Red overlays indicate the pump geometry and relevant displacement or separation. The reference nearest-neighbour spacing is $d=5.6\,\mu\mathrm{m}$. The lower panel compares experimental (violet), simulated with the 2D GGPE (yellow) and calculated with the reduced Stuart--Landau theory (green stars) synchronization delays $\Delta_{ij}$. Open circles, filled triangles, and asterisks correspond to $P/P_{\mathrm{thr}}=1.01$, $1.05$, and $1.10$, respectively. The node-and-edge diagrams beneath the horizontal axis identify the condensate pair associated with each value of $\Delta_{ij}$. Momentum-space intensities are shown on a linear scale and real-space intensities on a logarithmic scale. The momentum- and real-space scale bars represent $2\,\mu\mathrm{m}^{-1}$ and $10\,\mu\mathrm{m}$, respectively.}
    \label{fig2}
\end{figure}

\begin{figure*}[t]
    \centering
    \includegraphics[width = \textwidth]{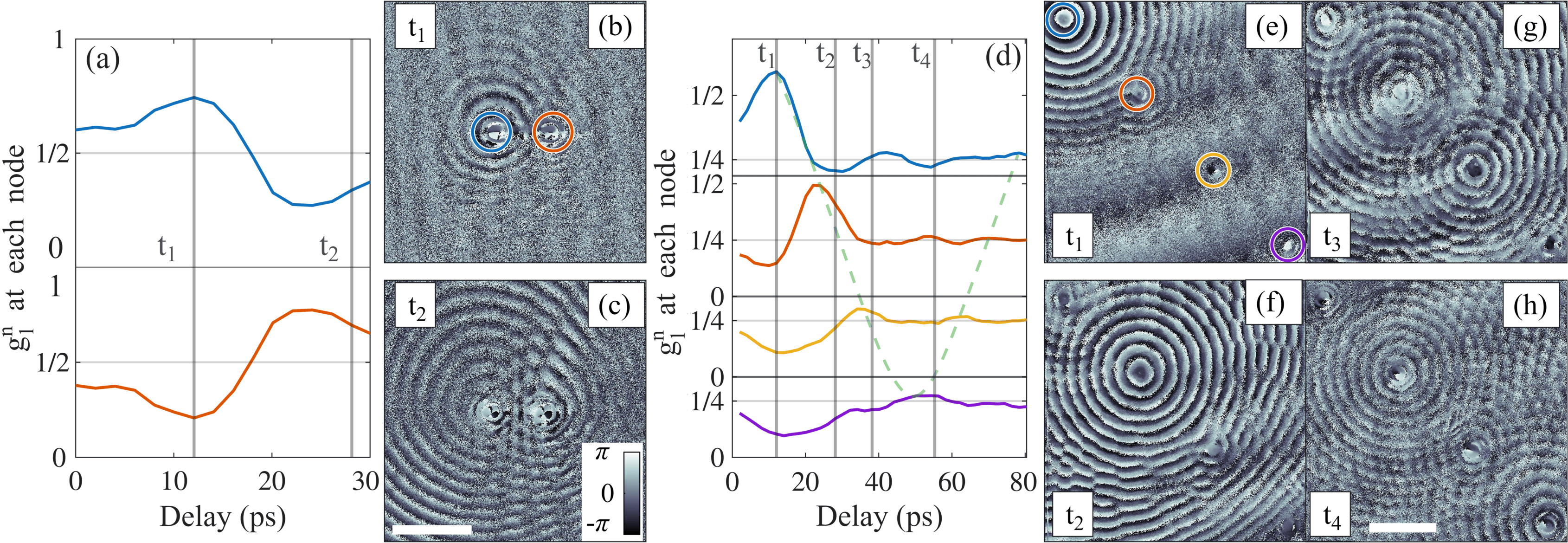}
    \caption{Propagation of a coherently seeded phase through a dyad and a linear chain. (a) Node-resolved normalized first-order coherence $g_{1,i}^{n}$ following resonant seeding of condensate 1 in a dyad with separation $20\,\mu\mathrm{m}$. (b,c) Reconstructed real-space phase at the times $t_1$ and $t_2$ marked in (a); blue and orange circles identify the two condensates and the corresponding traces. (d) Evolution of $g_{1,i}^{n}$ at the four nodes of a linear chain with $l_c = 32\,\mu\mathrm{m}$ after condensate 1 is seeded at zero delay. The trace colours correspond to the node outlines in (e), and the vertical grey lines mark the times $t_1$--$t_4$. The green dashed trajectory follows the node with the largest $g_{1,i}^{n}$ and highlights the pendulum-like transfer of the seeded phase. (e--h) Reconstructed phase maps at $t_1$--$t_4$, respectively. Grey horizontal lines at $1/2$ and $1/4$ indicate equal distribution of the normalized coherence over the dyad and four-node chain. Phase is displayed from $-\pi$ to $\pi$; white scale bars represent $20\,\mu\mathrm{m}$.}
    \label{fig3}
\end{figure*}

\subsection{Direct propagation of a seeded phase}

The measurements above determine when a spontaneously forming graph first acquires a stable relative phase. To observe the information carrier itself, we prepare an already condensed graph and impose a phase on one node with the resonant seed pulse. Only the part of the PL that remains coherent with the seed interferes reproducibly with the delayed reference. We normalize the node-resolved coherence as
\begin{equation}
    g^{\,n}_{1,i}(t) = \frac{g_{1,i}(t)}{\sum_j g_{1,j}(t)},
    \label{eq:gnorm}
\end{equation}
so that equal distribution over an $N$-node graph gives $g^{\,n}_{1,i} = 1/N$. This normalization improves the visibility of relative changes and the tolerance to noise at the cost of the absolute $g_1$ value.

In the dyad with $l_c = 20\,\mu$m (Fig.~\ref{fig3}(a--c)) the seeded component initially occupies condensate~1 and appears at condensate~2 as the first signal decays. The reconstructed phase maps show an expanding wavefront rather than a simultaneous response of both nodes. In the four-node chain (Fig.~\ref{fig3}(d--h)), maxima in $g^{\,n}_{1,i}$ occur sequentially at neighbouring condensates, and the dashed green trajectory in Fig.~\ref{fig3}(d) then returns through the chain, producing the pendulum-like exchange characteristic of delayed feedback~\cite{Topfer2020,Lang1980}. The seeded phase remains detectable for more than 50~ps (see Fig.\ref{fig3} (h)), an order of magnitude longer than the $\approx 5.5$~ps bare polariton lifetime, with a decay time of 10~ps at each node. Its persistence indicates that stimulated scattering at each pumped node regenerates polaritons carrying the arriving phase~\cite{Wertz2012}, while the native condensate population and reservoir noise progressively erase the externally referenced component.

Time-gated measurements on dyads of different separation (SM Sec.~S7) give a coherence propagation velocity of $2.8 \pm 0.3\,\mu\mathrm{m\,ps^{-1}}$, consistent with the group velocity $v_g = \hbar^{-1}\,\partial E/\partial k_\parallel=3 \pm 0.3\,\mu\mathrm{m\,ps^{-1}}$ at $k_\parallel \simeq 2\,\mu\mathrm{m}^{-1}$ inferred from the measured dispersion. No reproducible coherence is detected at the second condensate before the ballistic wavefront arrives. Phase information therefore propagates through the graph as a classical polariton field at the group velocity, and the slower, non-monotonic synchronization times of Figs.~\ref{fig1} and~\ref{fig2} arise after this causal transfer, through amplification, feedback and collective mode selection.

\subsection{Scaling towards extended networks}

The accumulated delays observed in short chains raise the question of whether graph-wide synchronization becomes prohibitively slow in larger networks---the size-dependence that Ref.~\cite{Cao2025} predicts to be absent. To address this we extended the coherence measurements to chains of three, five and nine condensates and to triangular lattices of up to $9 \times 9 = 81$ nodes [Fig.~\ref{fig4}]. To keep the graphs within the pumped field of view, the chains were compared at approximately equal total length, with lattice constants of 31, 16 and 8~$\mu$m respectively; the pairwise coupling therefore decreases with $l_c$, and the comparison isolates the effect of intermediate nodes at fixed end-to-end distance rather than at fixed coupling. Three trends emerge. First, $\Delta_{ij}$ between a given pair increases with the number of intermediate condensates, and in lattices with the number of rows irrespective of the number of columns, the triad being the only case in which all points lie within the error bars. Second, the central pair of a lattice is most affected by the addition of rows, whereas once the central pair is coherent the additional delay to full-lattice coherence is nearly constant across lattice sizes. Third, in the three-node chain the outer condensates become mutually coherent in less time than a round trip of the mediating field, $2\tau(d_{13}) = 2d_{13}/v_g$, showing that the intermediate node relays the phase by stimulated amplification rather than merely retransmitting it.

Numerical evaluation of the slowest Laplacian mode from the full matrix $\kappa_{ij}$ (SM Sec.~S5.5; green markers in Fig.~\ref{fig4}) and full GGPE simulations of the same geometries (SM Fig.~S11) reproduce this ordering, and indicate that dense networks, while able to enhance the effective coupling through the coherent addition of many same-phase inputs, are limited mainly by spatial and power inhomogeneities.
\begin{figure}
    \centering
    \includegraphics[width = \linewidth]{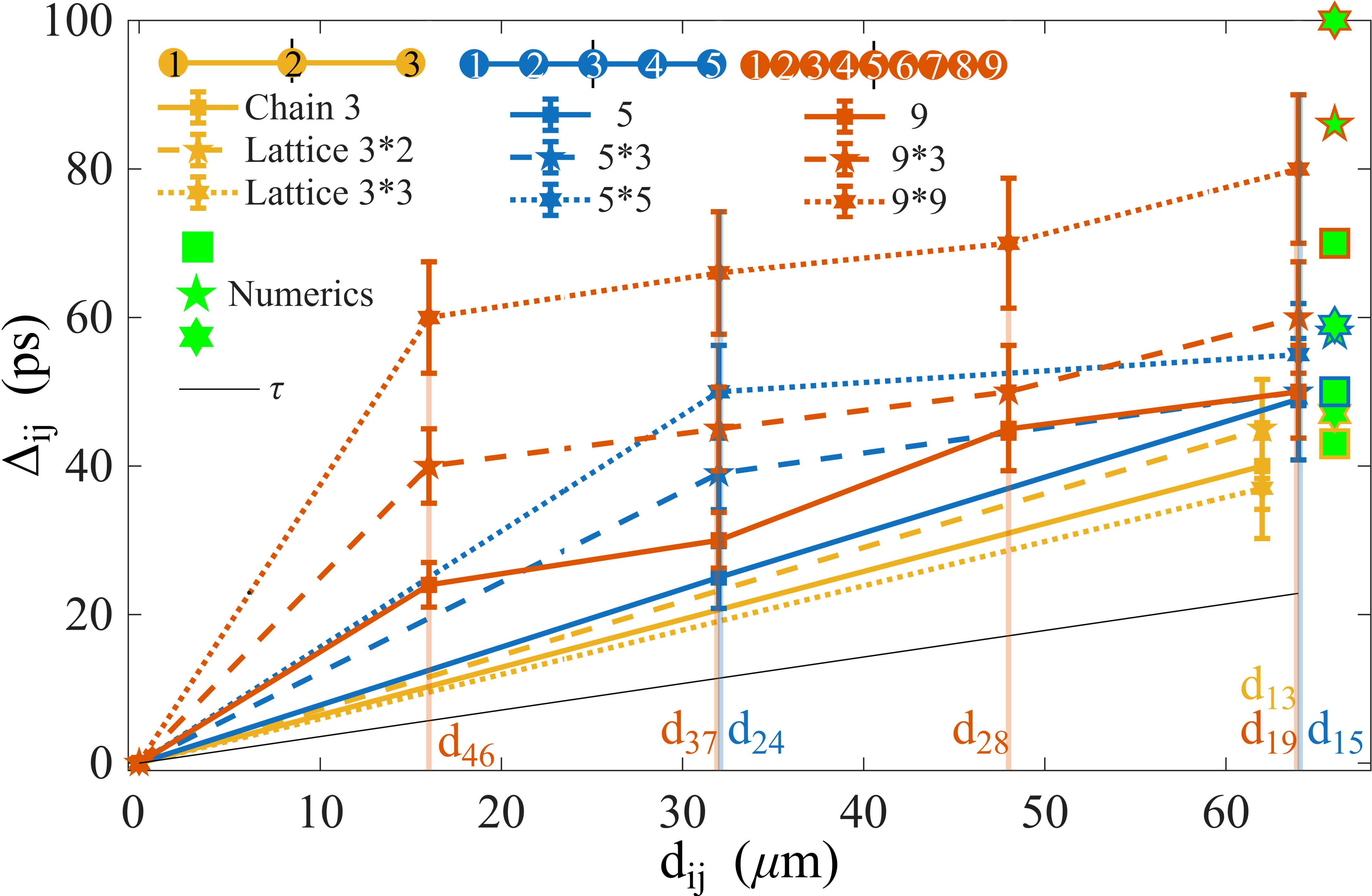}
    \caption{Scaling of coherence formation with network size. Synchronization delay $\Delta_{ij}$ as a function of the separation $d_{ij}$ between condensates $i$ and $j$ for chains of three (yellow), five (blue) and nine (orange) condensates, and triangular lattices of the labeled sizes (dashed lines). The chains have approximately equal total length, with lattice constants of 31, 16 and 8 $\mu$m respectively. Green markers are numerical estimates from the reduced graph ansatz (SM Sec.~S5.5) displaced from 64$\mu$m for better visibility. Zero on the vertical axis corresponds to the self-coherence time $T_{ii}$. Black solid line corresponds to minimal time of ballistic transport $\tau$. Error bars combine the uncertainty in assigning the first stable interference fringes with the shot-to-shot spread across repeated measurements.}
    \label{fig4}
\end{figure}

In context of size-dependent collective relaxation in oscillator networks both quasi-linear \cite{juhasz2025finite} and logarithmic corrections
to diffusive coherence growth \cite{kulczykowski2017phase,behera2026nanosecond} were reported. In this work we distinguish connectivity-driven acceleration in small clusters (dyad, triad) from collective relaxation in extended arrays, where additional intermediate and residual neighbors delay phase formation.
For arrays of fixed physical footprint, decreasing the spacing also changes the coupling, so oscillator number alone does not determine the expected scaling.
 The accumulated delays of Fig.~\ref{fig4} therefore do not compound linearly with network size: densely connected architectures offset the accumulation of pairwise delays because identical, symmetric neighbours reinforce rather than dilute the effective coupling. This is consistent with the size-independent formation time argued in Ref.~\cite{Cao2025}, with the important qualification that the measured time is set by collective mode selection and exceeds the ballistic transit time by up to an order of magnitude.


\section{Discussion and conclusion}
\label{sec:discussion}

The experiments separate three processes that are often conflated in discussions of polariton graph speed. First, each pumped node must form a locally coherent condensate at $T_c$. Second, its phase-carrying outflow must traverse the graph at the finite group velocity $v_g$~\cite{Wouters2008,Wertz2012}. Third, the delayed nonlinear network must select and stabilize a collective mode~\cite{Topfer2020,Yeung1999,Earl2003}. The synchronization delay $\Delta_{ij}$ isolates the third process. It can exceed the ballistic transit time by an order of magnitude and varies non-monotonically even in a two-node graph. The phase-seeding measurements close the argument from the other side: an imposed phase travels through the graph as a classical polariton field at $v_g = 2.8 \pm 0.3\,\mu\mathrm{m\,ps^{-1}}$, no mutual coherence appears before that wavefront arrives, and the excess delay is therefore entirely attributable to what happens after arrival---amplification by stimulated scattering at the receiving node, delayed feedback, and competition between the collective modes the complete graph supports.

The state supported at the onset of condensation is decisive. If the initial gain and wavevector distribution select a clean mode, a stable relative phase appears rapidly even when reservoir depletion later drives the system through a competing region; if adjacent modes compete at the onset, the weak and fluctuating effective coupling postpones mutual coherence. This is the polariton counterpart of the near-threshold mode-competition bottleneck in parametric-oscillator Ising machines~\cite{Strinati2021}, and of the shot-to-shot mode selection observed in single-shot condensation~\cite{Estrecho2018}. The reduced delay-coupled Stuart--Landau model~\cite{Lang1980,Harrison2020,Selivanov2012} makes the dependence explicit: the locking time is the inverse real part of the coupling coefficient at early times and inverse leading transverse root, given by the Lambert $W$ function~\cite{Corless1996,Asl2003}. It scales as the inverse effective coupling $1/|J\cos\Phi|$ evaluated with account to group and phase delays, diverging at the coupling zeros that separate ferromagnetic from antiferromagnetic branches~\cite{Topfer2020,Ohadi2016}. The finite momentum spread of the outflow washes out the higher-order zeros, which is why the measured dyad delay shows a single pronounced peak rather than a comb.

Graph topology modifies the same selection process. An equilateral triangle supplies mutually consistent inputs and synchronizes faster than a dyad; a vertex displacement of less than ten per cent of the lattice constant, corresponding to a bond-phase error $k_\parallel\epsilon \simeq 0.9$~rad, significantly decreases that advantage; linear chains introduce inequivalent nodes and a denser spectrum of pairwise modes, producing sequential and accumulated delays. The ordering is captured by the slowest mode of the weighted, delay-retarded graph Laplacian~\cite{Pecora1998,Arenas2008}, and it is opposite to that of degree-normalized Kuramoto models~\cite{Sakaguchi1986,Rodrigues2016}. The distinction is physical rather than conventional: in a polariton graph the coupling is a field that is amplified at the receiving node~\cite{Kalinin2018,Wertz2012}, so mode-consistent inputs add rather than average. To our knowledge this is the first direct experimental discrimination between the two coupling classes in a photonic oscillator network, and it implies that synchronization-time results derived for normalized Kuramoto networks should not be transferred to gain-mediated condensate lattices without modification.

These observations distinguish the communication speed of a polariton graph from its time-to-solution, mirroring the distinction between round-trip time and anneal time in coherent Ising machines~\cite{Mohseni2022,Inagaki2016,Honjo2021}. A caveat is in order. The time-to-solution used to benchmark Ising machines~\cite{Mohseni2022,Hamerly2019} combines the anneal time with the probability that a single run reaches the ground state; what we measure is the time at which the graph first acquires a reproducible relative phase, which need not be the XY ground state. Reference~\cite{Cao2025} shows that a polariton array can select any of its $N$ phase-locked configurations depending on pump power, with the ground state favoured only near threshold. Our $\Delta_{ij}$ is therefore the anneal-time component of the time-to-solution, measured in the near-threshold regime where the ground-state configuration is expected to dominate; combining it with a measured success probability, obtained by reading out the phase configuration shot by shot~\cite{Estrecho2018}, would give the full benchmark. Within that scope the results provide the experimental input needed to address how the convergence time of polariton XY simulators scales with system size~\cite{Cao2025}: graph-wide coherence across a nine-condensate chain is established within 150~ps, mediated pairs synchronize at speeds approaching the causal limit, and the same bound persists in lattices of up to 81 condensates~\cite{AristovThesis2025}. The accumulated delays observed in small sparse graphs do not compound linearly with network size, because densely connected architectures with identical, symmetric neighbours reinforce rather than dilute the effective coupling. This supports the size-independent formation time argued theoretically in Ref.~\cite{Cao2025}, with the qualification that the measured time is set by collective mode selection and exceeds the ballistic transit time by up to an order of magnitude. Analogous measurements in ultracold gases have tracked the buildup of phase coherence across an optical lattice \cite{Santra2017} and the relaxation of the relative phase in a bosonic Josephson junction\cite{pigneur2018relaxation}, both on millisecond timescales. Our system demonstrated similar mutual coherence development, but on a picosecond timescale.
Beyond the experimental results, the analytical framework provides a practical design tool. The mapping from the GGPE to the delay-coupled oscillator model is validated against full GGPE simulations for all geometries. All Stuart--Landau coefficients are fixed from the GGPE and single-condensate measurements; the only calibrated quantities are initial reservoir rate coefficients ($W,R$) in 2DGPE, fixed using experimental time-resolved PL and coherence evolution of single condensate, after which the model predicts the separation dependence of the dyad delay, parity and the ordering of all other geometries and powers. We numerically compared several layers of equation reductions. For regular graphs (dyad, ideal triangle) the locking time is available in closed form; for arbitrary graphs, linearization about the limit cycle reduces the problem to a numerically solvable determinant equation. The framework applies directly to the coupling schemes now being developed to extend polariton simulators beyond nearest-neighbour geometry---tailored aperiodic lattices~\cite{Alyatkin2025}, mirror-mediated long-range links~\cite{Liang2025} and programmable XY--Ising architectures~\cite{Kalinin2020}---each of which introduces additional delays and coupling phases whose effect on locking time can now be estimated before the experiment is built. It also transfers to room-temperature platforms in which XY spin Hamiltonians have been realized with perovskite condensates~\cite{Tao2022}, where shorter polariton lifetimes make the separation between transit time and locking time even more consequential.

Fast polariton graph processors should therefore be operated away from coupling zeros at condensation onset, with geometries that reinforce a single collective mode, and with pump-pattern fidelity sufficient to hold bond phases to a fraction of a radian. The combined synchronization and phase-seeding measurements, together with the reduction from the Gross--Pitaevskii description to delay-coupled Stuart--Landau oscillators with coefficients fixed by the physical parameters, provide a direct experimental and theoretical basis for evaluating these design choices in large arbitrary networks, and for benchmarking polariton simulators against other analogue optimization platforms on an equal, time-resolved footing.

\begin{acknowledgments}
DA wants to thank D.Dovzhenko for his advise and support on experimental part. This work was supported by the Russian Science Foundation (RSF), grant No.~24-72-10118, \url{https://rscf.ru/en/project/24-72-10118/}.
AA was supported by the state assignment at Steklov Mathematical Institute of Russian Academy of Sciences and by the Foundation for the Advancement of Theoretical Physics and Mathematics ``BASIS'' (grant No. 25-1-4-2-1)
\end{acknowledgments}


\endgroup
\clearpage
\begingroup
    
\setcounter{section}{0}
\setcounter{equation}{0}
\setcounter{figure}{0}

\renewcommand{\thesection}{S\arabic{section}}
\renewcommand{\theequation}{S\arabic{equation}}
\renewcommand{\thefigure}{S\arabic{figure}}
\renewcommand{\theHsection}{supp.\arabic{section}}
\renewcommand{\theHequation}{supp.\arabic{equation}}
\renewcommand{\theHfigure}{supp.\arabic{figure}}

\makeatletter
\patchcmd{\titleblock@produce}{\label{FirstPage}}{\label{SMFirstPage}}{}{}
\def\@startpage{\pageref{SMFirstPage}}
\patchcmd{\endthebibliography}{\label{LastBibItem}}{\label{SMLastBibItem}}{}{}
\patchcmd{\NAT@bibsetnum}{\ref{LastBibItem}}{\ref{SMLastBibItem}}{}{}
\makeatother

\title{Supplemental Material for ``Causal Speed Limit, Self-Coherence and Locking Time of a Polariton Graph Simulator''}

\author{D. Aristov}
\affiliation{Skolkovo Institute of Science and Technology, Territory of innovation center ``Skolkovo'', Bolshoy Boulevard 30, bld. 1, 121205 Moscow, Russia}

\author{A. Alexandrov}
\affiliation{Steklov Mathematical Institute of Russian Academy of Sciences, Moscow, 119333, Russia}
\affiliation{Laboratory of Complex Networks, Center for Neurophysics and Neuromorphic Technologies, Moscow, Russia}

\author{P. G. Lagoudakis}
\affiliation{Skolkovo Institute of Science and Technology, Territory of innovation center ``Skolkovo'', Bolshoy Boulevard 30, bld. 1, 121205 Moscow, Russia}

\date{\today}
\maketitle
\raggedbottom
\section{Numerical model} \label{app1}

In this work two-dimensional polariton condensate macroscopic wavefunction $\psi(\mathbf{r},t)$ is modeled using the well known generalized Gross-Pitaevskii equation coupled to a rate equation describing the laser-driven exciton active reservoir $n_a(\mathbf{r},t)$ ~\cite{sm-Carusotto2013qfluids},
\begin{align} \notag
    & i\frac{\partial \psi}{\partial t}  = \bigg[-\frac{\hbar\nabla^{2}}{2m} + \frac{i}{2}\left(R n_a - \gamma\right) + \alpha|\psi|^{2} \\ 
    & + G \left(n_a + n_I \right)\bigg]\psi ,
    \label{eq.GPE} \\
    & \frac{\partial n_a}{\partial t}  = -\left(\Gamma_A  + R|\psi|^2\right)n_a + W n_I
    \label{eq.Res1}, \\
    & \frac{\partial n_I}{\partial t}  = -\left(\Gamma_I  + W\right)n_I + P(\mathbf{r}).
    \label{eq.Res2}
\end{align}
Here, $m$ is the polariton mass, $\gamma^{-1}$ the polariton lifetime, $G = 2 g |\chi|^2$ and $\alpha = g |\chi|^4$ are polariton-reservoir and polariton-polariton interaction strengths, respectively, $g$ is the exciton-exciton Coulomb interaction strength, $|\chi|^2$ is the excitonic Hopfield fraction of the polariton, $R$ is the scattering rate of active reservoir excitons into the condensate, $\Gamma_{A,I}$ is active and inactive reservoir decay rate respectively, $W$ is scattering rate of inactive reservoir to active reservoir. The parameters are based on typical GaAs microcavity properties and fitting to previous experiments~\cite{sm-Topfer_ComPhys2020,sm-Alyatkin_PRL2020} and theoretical investigations~\cite{sm-wang2021reservoir}: $m = 6.1 \times 10^{-5} m_0$ where $m_0$ is the free electron mass; $\gamma^{-1} = 5.5$ ps; $|\chi|^{2}=0.4$ since our cavity is negatively detuned; $\hbar \alpha = 1.89 \, \mu\mathrm{eV\,\mu m^{2}}$; $G=5\alpha$; $\hbar R = 258 \, \mu\mathrm{eV\,\mu m^{2}}$; and $W = 0.0024$~ps$^{-1}$; $\Gamma_{A}^{-1}=20$~ps; $\Gamma_{I}^{-1}=500$~ps. By decreasing $W$ and increasing $R$ relative to previous theoretical investigations, we were able to match our experimental observations of $k_0=1.95$ $\mu$m$^{-1}$ in the center of the ring and condensation time delay after pump pulse arrival, which, to the best of our knowledge, has not been simulated previously.
Pump profile $P(\mathbf{r})=\sum_i^NP_0e^{-(r-r_i)^2/2\sigma_p^2}$ where $N$ is total number of condensates, $P_0$ is pump power and $\sigma_p= 2\ \mu$m, corresponding to 4.7 $\mu$m FWHM to account for finite value of excitonic drift. 
The noise term is added to the right hand side of Eq.~\eqref{eq.GPE} written $\dots + d\theta_\Sigma(t)/dt$ with $\langle d\theta_\Sigma(\mathbf{r},t) d\theta_{\Sigma'}(\mathbf{r}',t') \rangle = 0$ and $\langle d\theta_\Sigma(\mathbf{r},t) d\theta^*_{\Sigma'}(\mathbf{r}',t') \rangle  = \xi(r) \delta_{\Sigma \Sigma'} \delta(\mathbf{r}-\mathbf{r}') \delta(t-t')$ are the correlators of the complex-valued random Gaussian noise, and $\xi(r)=\xi_0(n_A+n_I)+\xi_1$ denotes its strength, which naturally depends on the excitonic density distribution. Values used for simulations are: $\xi_0=0.01$, $\xi_1=0.15$.
Lastly, given the disorder present at the large spatial scales of the experiment we include a random potential landscape in our simulation given by $V(\mathbf{r})$ generated as a random Gaussian-correlated potential~\cite{sm-savona2007effect}. The disorder potential was generated with 1.5 $\mu$m correlation length and 0.03 meV root mean squared amplitude. Simulations used for coherence extraction are repeated 1000 times with independent noise realizations to ensure smooth coherence profile.

\section{Experimental methods} \label{app2}
\subsection{Sample}
The sample is a planar, strain-compensated $2\lambda$ GaAs microcavity with a quality factor $Q \simeq 1.2\times10^{4}$, a Rabi splitting of $\approx 8$~meV and a cavity--exciton detuning of $\approx -2.5$~meV at the measurement position~\cite{sm-cilibrizzi2014polariton}. The cavity is bounded by 26 pairs of GaAs/AlAs$_{0.98}$P$_{0.02}$ at the bottom and 23 pairs at the top, and contains three pairs of 6~nm In$_{0.08}$Ga$_{0.92}$As quantum wells (QWs) embedded at the antinodes of the optical field. Two additional QWs at the first and last nodes of the field act as carrier-collection wells. The sample was held in an open-cycle helium cryostat at $\approx 10$~K and a pressure of order $10^{-6}$~hPa. The quoted quality factor, Rabi splitting and detuning were determined at the measurement position from the momentum-resolved PL below threshold.

\begin{figure}[!htbp]
    \centering
    \includegraphics[width = \linewidth]{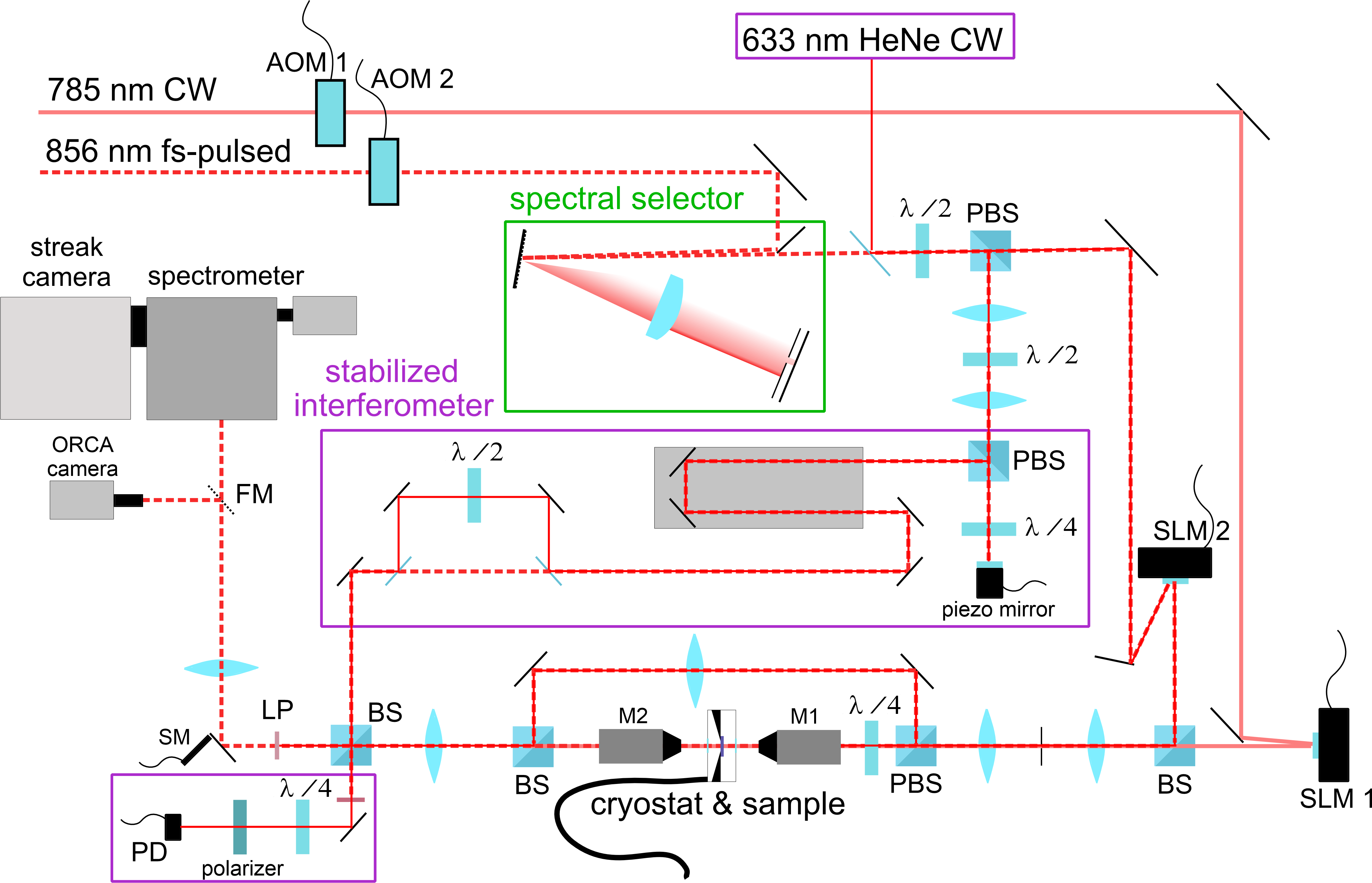}
    \caption{Scheme of experimental setup. Here M is microscope, AOM - Acousto-Optic Modulator, PD - photodiode, SLM - Spatial Light Modulator, PBS - Polarization Beam Splitter, BS - Beam Splitter, SM - stepper motor, TS - translational stage, FM - flipping mirror. Violet area indicates part of the setup dedicated to stabilized interferometry. Green area outlines part of the setup used for spectrum cutting of pulsed laser used for phase seeding. }
    \label{Figs1}
\end{figure}

\subsection{Excitation and detection for the synchronization measurements}
For the synchronization measurements (main-text Figs.~1--4 and~6, and Secs.~\ref{app3} and~\ref{app4}) the condensates were generated by non-resonant pulsed excitation at 783.5~nm, in the first reflectivity minimum of the Bragg mirror, with 150 fs pulses at 80 MHz repetition rate. The pulse train was additionally chopped by an acousto-optic modulator at 1~kHz with a 10\% duty cycle to avoid sample heating. The pump profile was generated by modulating the beam with a reflective phase-only spatial light modulator (SLM) addressed with a Gerchberg--Saxton hologram; after isolation of the zero-order reflection the beam was focused at normal incidence onto the sample through a microscope objective of numerical aperture $\mathrm{NA}=0.42$. The pump spots had a full width at half maximum of $\approx$3.5~$\mu$m, and residual spot-to-spot intensity variations were kept below 5\% by iterative correction of the hologram against the imaged pump profile. For these measurements the reflected PL was collected through the same objective; conjugate optical relays projected either the real-space or the momentum-space PL onto an ORCA CCD camera or onto the entrance slit of a streak camera with a temporal resolution of 2~ps and a bin width of 0.2~ps. The threshold $P_{\mathrm{thr}}$ of each structure was identified from the nonlinear increase of the integrated PL with pump power.

\begin{figure}
    \centering
    \includegraphics[width=0.5\linewidth]{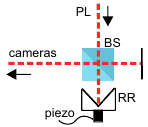}
    \caption{Scheme of short-arm interferometer. RR - retroreflector.}
    \label{Figs1_5}
\end{figure}

\subsection{Homodyne and heterodyne interferometry}
For the experiments presented in main-text Figs.~2--4 and~6 and in Secs.~\ref{app3} and~\ref{app4}, the parts of the setup outlined in green and violet in Fig.~\ref{Figs1} were not used; instead the stepper-motor stage before the streak camera on the detection path was replaced by a short-arm retroreflective Michelson interferometer (Fig.~\ref{Figs1_5}) with arms of $\approx 5$~cm. The retroreflector inverts the real-space image about a chosen centre: for homodyne measurements the centre of inversion was placed on the condensate of interest, and for heterodyne measurements midway between the selected pair. This simple arrangement allows time-resolved real-space homodyne and heterodyne interferometry without active stabilization. A horizontal slice of the interferogram through the selected pair was projected onto the streak-camera slit while a piezoelectric actuator stepped the relative path length in increments of 10~nm over $\approx$ 3 fringe periods; streak images at each step were accumulated over 10 seconds of excitation pulses. At each position $x$ and time $t$ the phase scan was fitted to
\begin{equation}
    I(x,t,\varphi) = I_{\mathrm{bg}}(x,t) + A(x,t)\cos\bigg[\varphi + \theta(x,t)\bigg],
    \label{eq:fringe}
\end{equation}
giving $g_1(x,t) = A/I_{\mathrm{bg}}$ and $\theta(x,t)$. Coherence onset was assigned by the persistence criterion stated in the main text (fringes of consistent period and phase over ten consecutive temporal bins, i.e.\ 2~ps). Close to threshold, limited signal-to-noise can obscure the earliest fringes; the uncertainty on $T_{ii}$ and $T_{ij}$ therefore spans the full interval over which the first stable oscillations can be assigned, added in quadrature to the standard deviation across several independent repetitions of each configuration. Each data point in main-text Figs.~2--4 and~6 represents at least 2 repetitions.

\subsection{Stabilized interferometry and resonant seeding}
The phase-seeding measurements (main-text Fig.~5, Secs.~\ref{app6} and~\ref{app7}) used a continuous-wave non-resonant pump at 785~nm, gated by the acousto-optic modulator at 10~kHz with a 5\% duty cycle to limit sample heating, to maintain the condensate graph; for these measurements the transmitted PL was collected. A femtosecond pulse at 856~nm was spectrally narrowed with a spectral selector consisting of a diffraction grating, a cylindrical lens and a mirror with two adjustable razor blades (green area in Fig.~\ref{Figs1}) until its bandwidth matched the condensate emission linewidth, and resonantly seeded a single condensate at a power below $0.01\,P_{\mathrm{thr}}$. Independent SLMs shaped the non-resonant and resonant beams. One part of the seed pulse was injected into the selected condensate and the other served as the interferometric reference. The stabilized scanning interferometer (violet area in Fig.~\ref{Figs1}) follows the well-known scheme~\cite{sm-wehner1997scanning,sm-lagoudakis2010physics} in which a co-propagating 633~nm HeNe beam, photodiodes, polarizing optics and a proportional--integral--derivative feedback loop acting on a piezoelectric mirror protect a long-arm scanning Michelson interferometer from mechanical vibrations. The node-resolved coherence $g_{1,i}(t)$ was obtained from the fringe visibility at each condensate as a function of seed--reference delay and normalized according to main-text Eq.~(11). Propagation velocities were extracted from streak-camera-selected temporal windows of 160~ps, which suppress the much larger time-integrated emission of the continuous-wave-supported condensate (Sec.~\ref{app7}); the resulting $v_g$ was cross-checked against the polariton dispersion measured in momentum space at the same detuning. The implications of phase seeding and stabilized interferometry are discussed in Secs.~\ref{app6} and~\ref{app7}.

\section{Single condensate: coherence onset} \label{app3}
We first define the coherence onset for the most basic polaritonic system: a single condensate excited with one Gaussian pulsed non-resonant pump spot. The time evolution of the PL from one condensate pumped above threshold is shown in Fig.~\ref{Figs2}(b). 
\begin{figure}[!htbp]
    \centering
    \includegraphics[width = \linewidth]{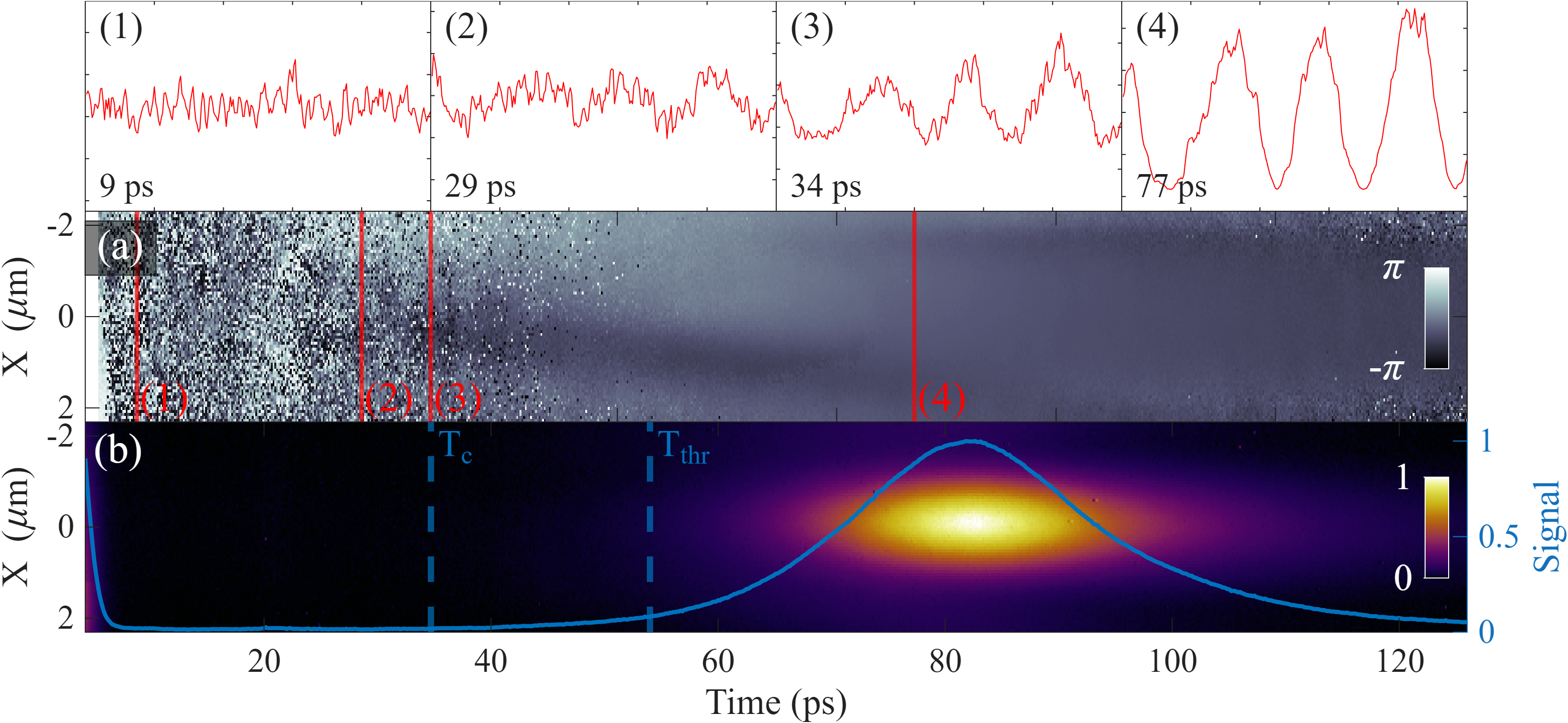}
    \caption{Interference patterns extracted from the center position ($X=0\space \mu m$) of single condensate PL homodyne interference (1-4). Phase map extracted with sin fitting (a) with red lines corresponding to times at which interference signal is shown. Bare PL from single condensate (b), excited at time = 0 ps. Blue solid line is a section of signal at ($X=0\ \space\mu m$) and dashed line shows earliest time where $\text{T}_{thr}$ would be if determined using linear extrapolation.}
    \label{Figs2}
\end{figure}

By interfering the emission with its inverted image (Sec.~\ref{app2}) we extract the phase and the degree of first-order coherence $g_1$ between a condensate and itself (homodyne) or between neighbours (heterodyne). Homodyne interferometry detects the time at which a condensate has reached a coherent state, characterized by a single wavefunction with uniform phase. Figure~\ref{Figs2}, panels (1--4), shows the interferometric signal at successive times after the arrival of the pump pulse: the initially noisy signal (1) is gradually replaced by coherent PL (2--3) that preserves a fixed period and phase (4). The time at which we observe the first evidence of coherence in the homodyne configuration we call $T_c$, the condensation time. The same criterion applied to the heterodyne configuration defines the time of mutual coherence $T_{ij}$ between condensates $i$ and $j$. Note that $T_c$ is smaller than $T_{\mathrm{thr}}$, the time obtained by linear extrapolation of the PL intensity before and after its nonlinear rise (blue dashed line in Fig.~\ref{Figs2}(b)); an intensity-based criterion therefore overestimates the condensation time, which highlights the importance of the interferometric determination.

\section{Mutual coherence delay and the mode-competition regime} \label{app4}
Using the self- and mutual-coherence times of the previous section we define the delay of coherence formation between condensates $i$ and $j$ as $\Delta_{ij} = T_{ij}-T_c$, where $T_c$ is averaged over all condensates and does not depend on their relative position. In addition to the data presented in the main text (Fig.~2(e), which shows the same $\Delta_{12}$ values as the first column of Fig.~\ref{Figs3}), Fig.~\ref{Figs3} shows the smooth transition from a clean antiferromagnetic (AFM) mode through the mode-competition (MC) regime to the ferromagnetic (FM) mode. In panel (B) the mode order changes from the first antiferromagnetic (two lobes) to the first ferromagnetic (three lobes) mode. Where condensation starts under conditions corresponding to mode competition, coherence formation is considerably delayed, as indicated by $\Delta_{12}$ in the first column.

\begin{figure}[!htbp]
    \centering
    \includegraphics[width=\linewidth]{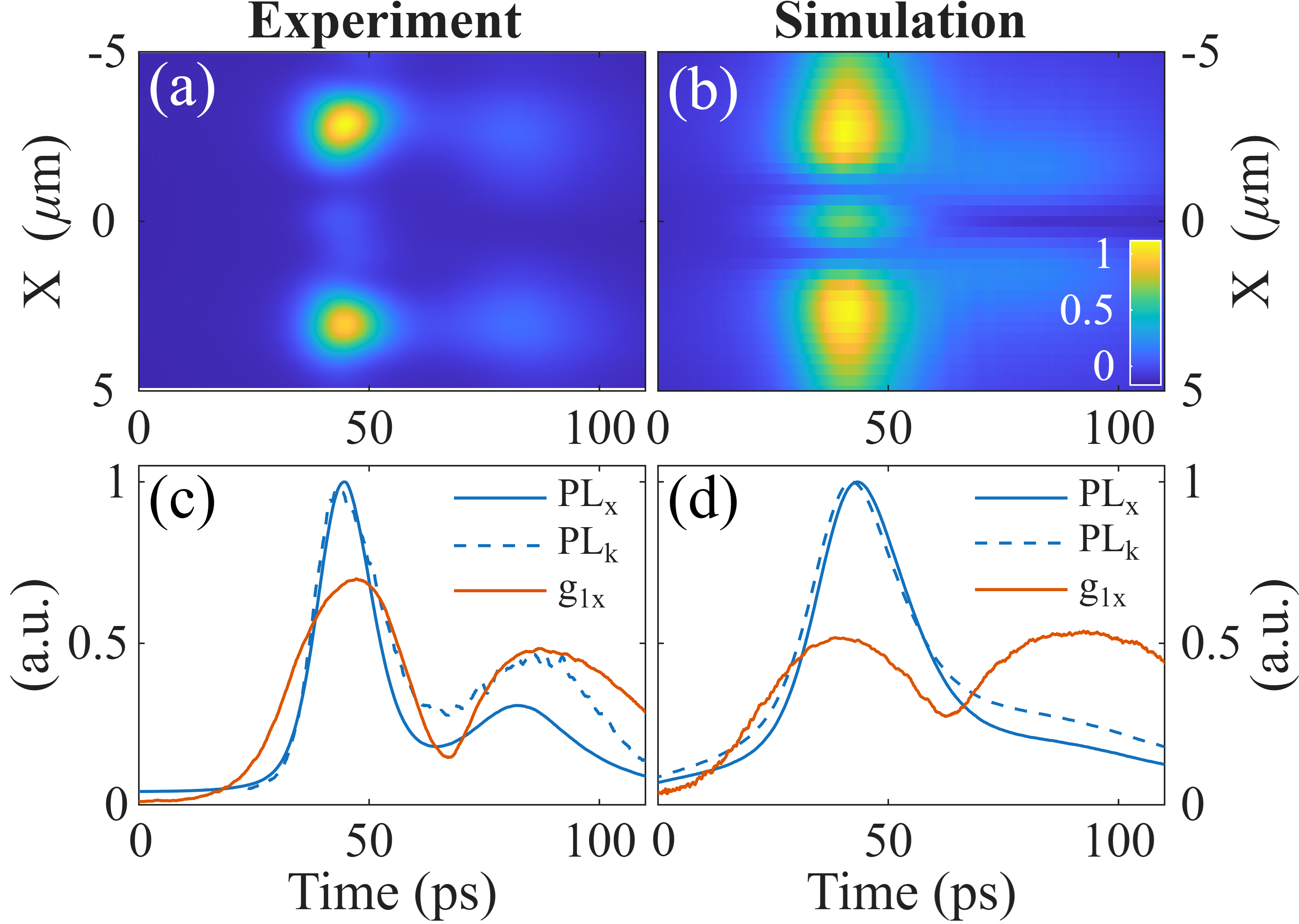}
    \caption{Amplitude death from time-resolved real-space PL (a), horizontal sections of normalized real-space PL, k-space PL and self-coherence (c, blue sold, dash and orange). Corresponding 2DGPE simulation (b,d).}
    \label{Figs35}
\end{figure}
In discussing the synchronization delay $\Delta_{12}$ of polariton dyads we adopted the explanation that mode-competition intervals are characterized by stochastic phase perturbations, which is why the mutual coherence and relative phase are unresolvable by multi-shot averaged interferometry in the MC regime. This is further supported by Fig.~\ref{Figs35}: the amplitude death observed both in real space and in Fourier space is followed by a sharp decrease of the coherence $g_1$. The simulations predict the same coherence behaviour, with a much less pronounced signature in the PL intensity.

\begin{figure}[!htbp]
    \centering
    \includegraphics[width = \linewidth]{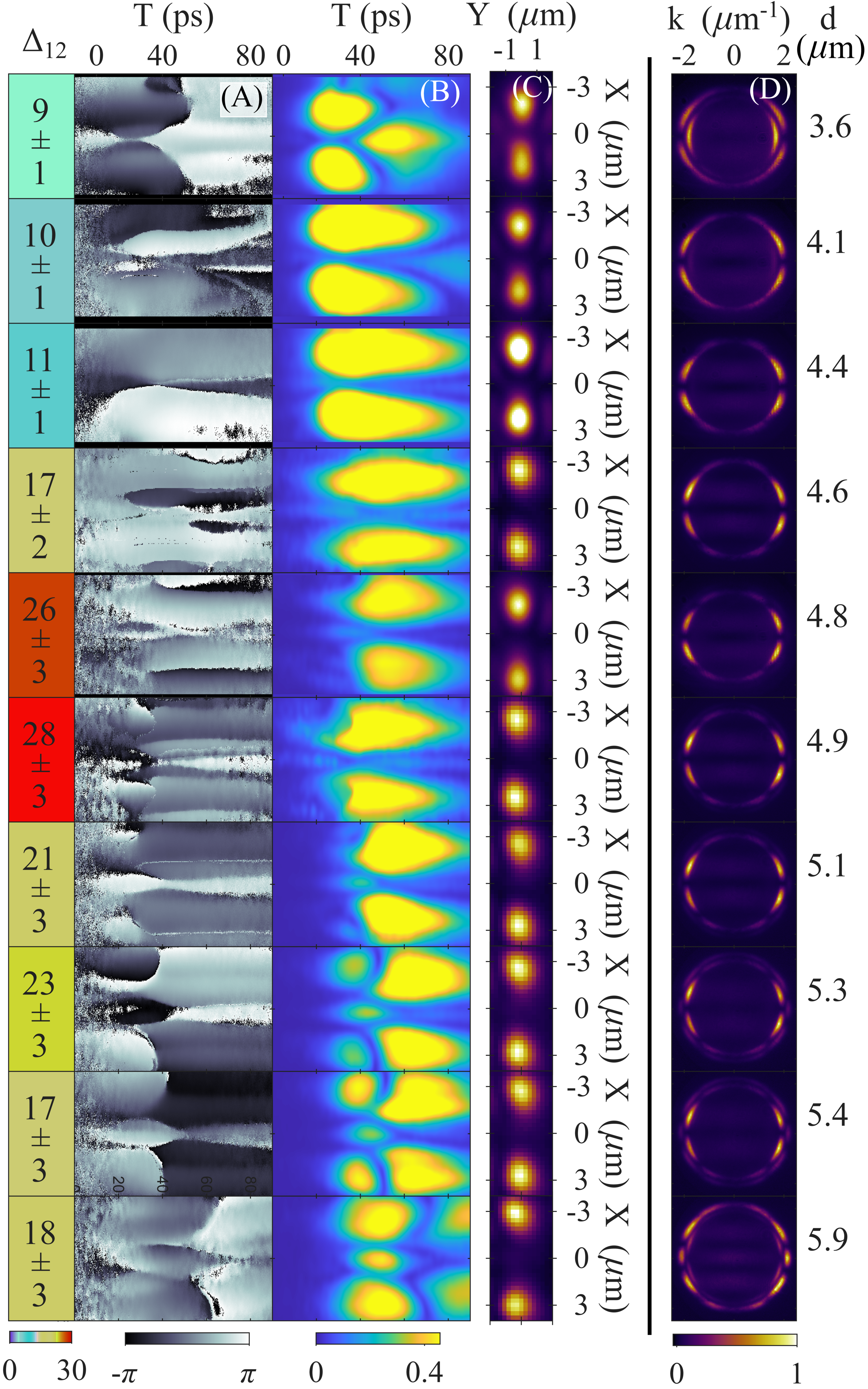}
    \caption{Synchronization delays $\Delta_{12}$, time-resolved heterodyne phase (A) and $g_1$ (B) for condensate dyads of separation d and 1.01 $P/P_{thr}$. Corresponding real (C) and k-space (D) PL images. }
    \label{Figs3}
\end{figure}

\begin{figure}[!htbp]
    \centering
    \includegraphics[width = \linewidth]{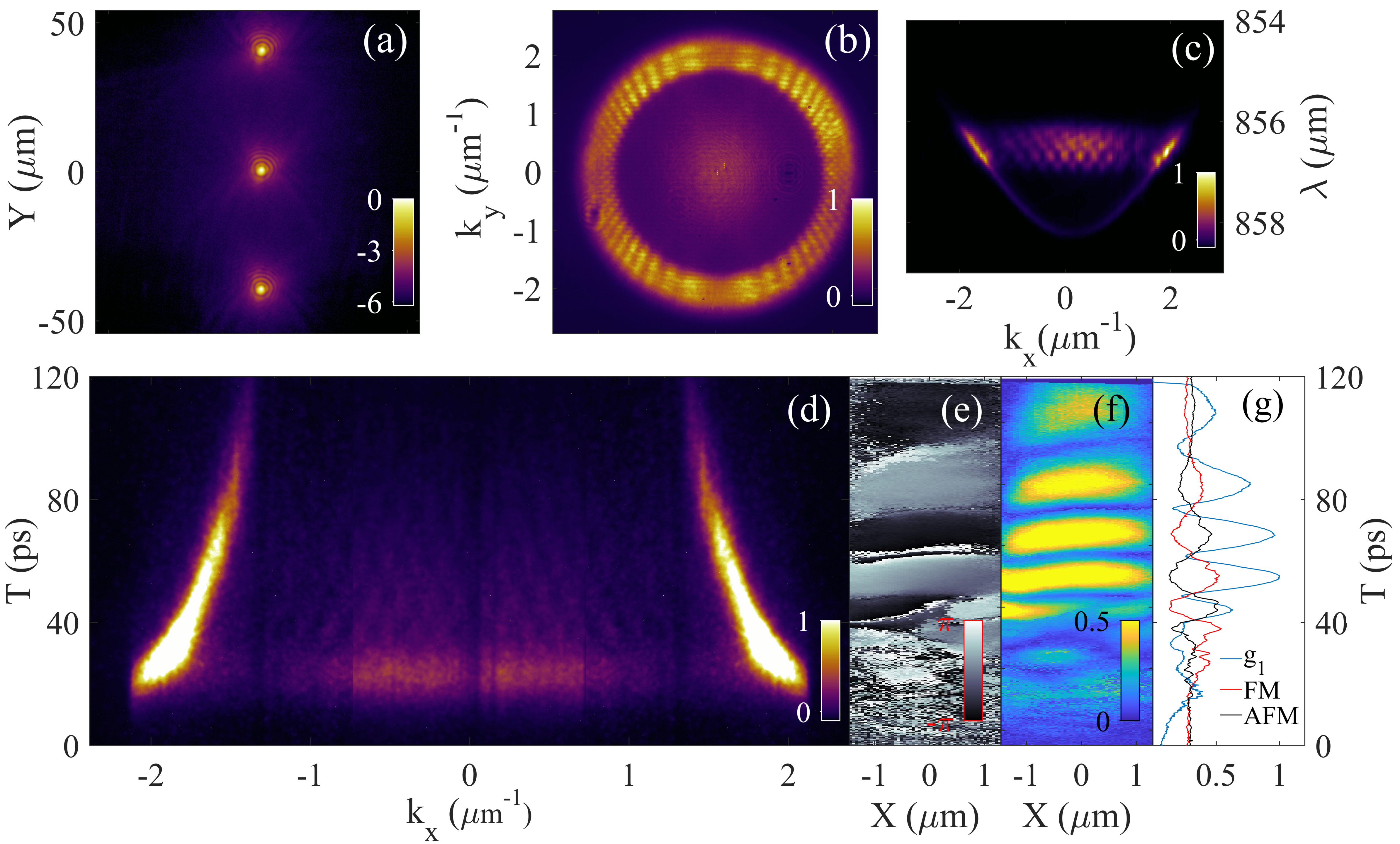}
    \caption{Real (a) and momentum-space (b) PL from triad with lattice constant 40 $\mu$m at 1.2 P/P$_{\text{thr}}$. Dispersion, showing multiple modes (c) and time-resolved momentum-space (d). Phase (e) and $g_1$ (f) maps, obtained from heterodyne interferometry between edge condensates. Time evolution of $g_1$ profile (blue line), together with amplitudes of ferro (red line) and anti-ferromagnetic (black line) modes (g), extracted from time-resolved far field PL. All color-scales are linear except (a). FM and AFM values on (g) are given in arb. values.}
    \label{Figs4}
\end{figure}

The effect of mode switching is seen more clearly at large separation, where the spacing between modes is smaller. Figure~\ref{Figs4} shows the mode evolution of a triad of condensates, featuring several consecutive modes and regions of mode competition between them (panel (d)). The changes of relative phase and of $g_1$ follow the intensity profiles of the FM and AFM modes (panel (g)), extracted from several central fringes of the time-resolved far-field images. This example also illustrates that at large separations the determination of $T_{ij}$ carries an unavoidable uncertainty owing to the presence of many closely spaced modes and MC regions.

\section{Analytical model for the synchronization delay in polariton graphs}
\label{app5}

\subsection{Reduction to delay-coupled Stuart--Landau oscillators}
\label{app5a}

The main text shows that a pair of condensates locks fastest when the
surrounding graph supplies mutually consistent inputs (the ideal
triangle), more slowly in isolation (the dyad), and more slowly still
when it is embedded in a chain of inequivalent neighbours
(main-text Fig.~4). At the same time, the full five-node chain
synchronizes only about twice as slowly as a dyad of the same lattice
constant, although its end nodes are four times further apart.
Likewise, the dependence of the dyad delay on separation
(main-text Fig.~3) is strongly non-monotonic. To describe these
observations analytically we start from the coupled GGPE for the case of dyad.
Energy coefficients are divided by $\hbar$; their products with
the appropriate densities have units of a rate:
\begin{align}
\label{eq:ggpe}
i\partial_t\Psi={}&
\bigg[
-\frac{\hbar\nabla^2}{2m}
-\frac{i\gamma}{2}
+\alpha|\Psi|^2
\nonumber\\
&+
\sum_{j=1}^{2}
\left\{
G\left(n_A^{(j)}+n_I^{(j)}\right)
+\frac{iR}{2}n_A^{(j)}
\right\}
\bigg]\Psi.
\end{align}
Here $n_A^{(j)}$ and $n_I^{(j)}$ are the active and inactive
reservoir densities created by pump spot $j$, $G$ is the
reservoir-induced blueshift coefficient, $R$ is the stimulated
scattering coefficient, $\gamma$ is the polariton loss rate,
and $\alpha$ is the polariton--polariton interaction coefficient.
A \emph{site} is one localized pumped region and its associated
condensate. The reduction assumes that one fixed spatial profile per site
adequately represents the field during the interval of interest.

For fixed reference reservoirs, define
\begin{equation}
    \overline U_i(\bm r)=G\left(\overline n_A^{(i)}+\overline n_I^{(i)}\right)+\frac{iR}{2}\overline n_A^{(i)}.
\end{equation}

We assume fixed normalized profiles and use the kinetic energy operator,
operator:
\begin{equation}
\label{eq:site-mode}
\int|\varphi_i|^2\,d^2r=1,
\qquad
T=-\frac{\hbar\nabla^2}{2m}.
\end{equation}
Normalization removes the overall amplitude while retaining
spatial shape and phase.

Next, we define the two-mode approximation:
\begin{equation}
\label{eq:ansatz}
    \Psi(\bm r,t)\simeq c_1(t)\varphi_1(\bm r)+c_2(t)\varphi_2(\bm r).
\end{equation}
The profiles $\varphi_i(r)$ can be selected either using analytical shape \cite{sm-Berloff_NatMat2017} or result of~\eqref{eq.GPE} numerical solution and held fixed after selection. Time-evolving complex amplitudes $c_i(t)$ is instantaneous, therefore such approximation discards shape evolution, time delay memory and non-orthogonal contributions. If one wants to explore correct memory and delay contribution, introduction of additional traveling modes or memory kernel~\cite{sm-zwanzig1961memory} is logical next step, which goes beyond the scope of this work. By substituting the ansatz~\eqref{eq:ansatz} into~\eqref{eq:ggpe} and integrating out $\varphi_i(r)$, one reaches the following equation for $c_i(t)$:
\begin{align}
\label{eq:projected}
&iD\dot{\bm c_i}
=
\left(T_{ii}-\sigma T_{ji}+B_{ii}-\sigma B_{ji}\right)c_{i}-iD\gamma /2c_i+\\ \notag 
&\left(T_{ij}-\sigma T_{jj}+B_{ij}-\sigma B_{jj}\right)c_{j}+D\sum_{bcd} \widetilde Q_{ibcd}c_bc_c^*c_d,
\end{align}
where
\begin{equation}
    D=(1-\sigma^2);\qquad
    \sigma=\langle\varphi_1,\varphi_2\rangle=\int\varphi_1^*\varphi_2\,d^2r\in\mathbb R.
\end{equation}
Linear independence implies $|\sigma|<1$. Kinetic overlap integral can be written as
\begin{equation}
    T_{ij}=
\int\varphi_i^*T\varphi_j\,d^2r,
\end{equation}
\label{eq:T12}
describing both kinetic self-energy $(i=j)$ and kinetic overlap that can be regarded as transport. Family of reservoir-mediated overlap integrals is given by
\begin{equation}
    B_{ij}=\beta_{j1i}+\beta_{j2i}=
\int
\varphi_i^*
\left(\overline U_1+\overline U_2\right)
\varphi_j\,d^2r.
\end{equation}
Since we assume that $\overline U_i$ has spatial profile of the pump, those integrals represent interaction masked by reservoir profile, thus giving corrections arising from the presence of blueshifting potential, as well as gain.
The kinetic term can remain nonzero when both reservoirs vanish, which is useful in case of coupling of resonantly excited condensates. The subtraction corrects the nonorthogonal coordinates. Indeed, we have $\langle\varphi_i,\Psi\rangle=c_i+\sigma c_j$. Nonlinear terms in theory represent combination of two quantities,
\begin{equation}
    \chi_i=\sum_a\varphi_a(S^{-1})_{ai},\qquad
    \widetilde Q_{ibcd}=\int\chi_i^*\alpha\,\varphi_b\varphi_c^*\varphi_d\,d^2r.
\end{equation}
We neglect mixed terms, retaining only 
\begin{equation}
    \sum _{bcd }\widetilde Q_{ibcd}c_bc_c^*c_d\approx\widetilde Q_{iiii}|c_i|^2c_i=Q_{i}|c_i|^2c_i.
\end{equation}
Dynamics of reservoirs are governed by
\begin{align}
\label{eq:reservoirs}
    \partial_t n_A^{(i)}(r,t)&=-\left(\Gamma_A+R|\Psi(r,t)|^2\right)n_A^{(i)}(r,t)
    +Wn_I^{(i)}(r,t),\nonumber \\ 
    \partial_t n_I^{(i)}(r,t)&=-(\Gamma_I+W)n_I^{(i)}(r,t)
    +P_i(\bm r,t),
\end{align}
and we can neglect their profile change over time of evolution,
\begin{align}
\label{eq:reservoirs2}
\partial_t \overline{n}_A^{(i)}(t)
&=
-\left(\Gamma_A+U_0R|c_i(t)|^2\right)\overline{n}_A^{(i)}(t)
+W\overline{n}_I^{(i)}(t),
\nonumber\\
\partial_t \overline{n}_I^{(i)}(t)
&=
-(\Gamma_I+W)\overline{n}_I^{(i)}(t)
+P_i^{eff}(t),
\nonumber\\
P_i^{eff}(t)&=\int\varphi_i^*P_i(r,t)\varphi_id^2r=P_0\int\varphi_i^*p_i(r,t)\varphi_id^2r.
\end{align}
Where $P_0$ is the peak value of the Gaussian pump profile and $U_0=\int|\varphi|^4d^2r$ We call Eqs. ~\eqref{eq:projected} and~\eqref{eq:reservoirs2} as Model 1. It is the most comprehensive 2-mode model, given that cross-term nonlinearities and reservoir profile are not important for the study. It is capable of reproducing mode competition and blueshift with time, as well as reservoir depletion. However, with each term being complex overlap integral, which has to be reevaluated at each time step, where k-vector and respective phase of $\varphi_i(r)$ changes, such model is still computationally extremely heavy.
\begin{figure}[!htbp]
    \centering
    \includegraphics[width = \linewidth]{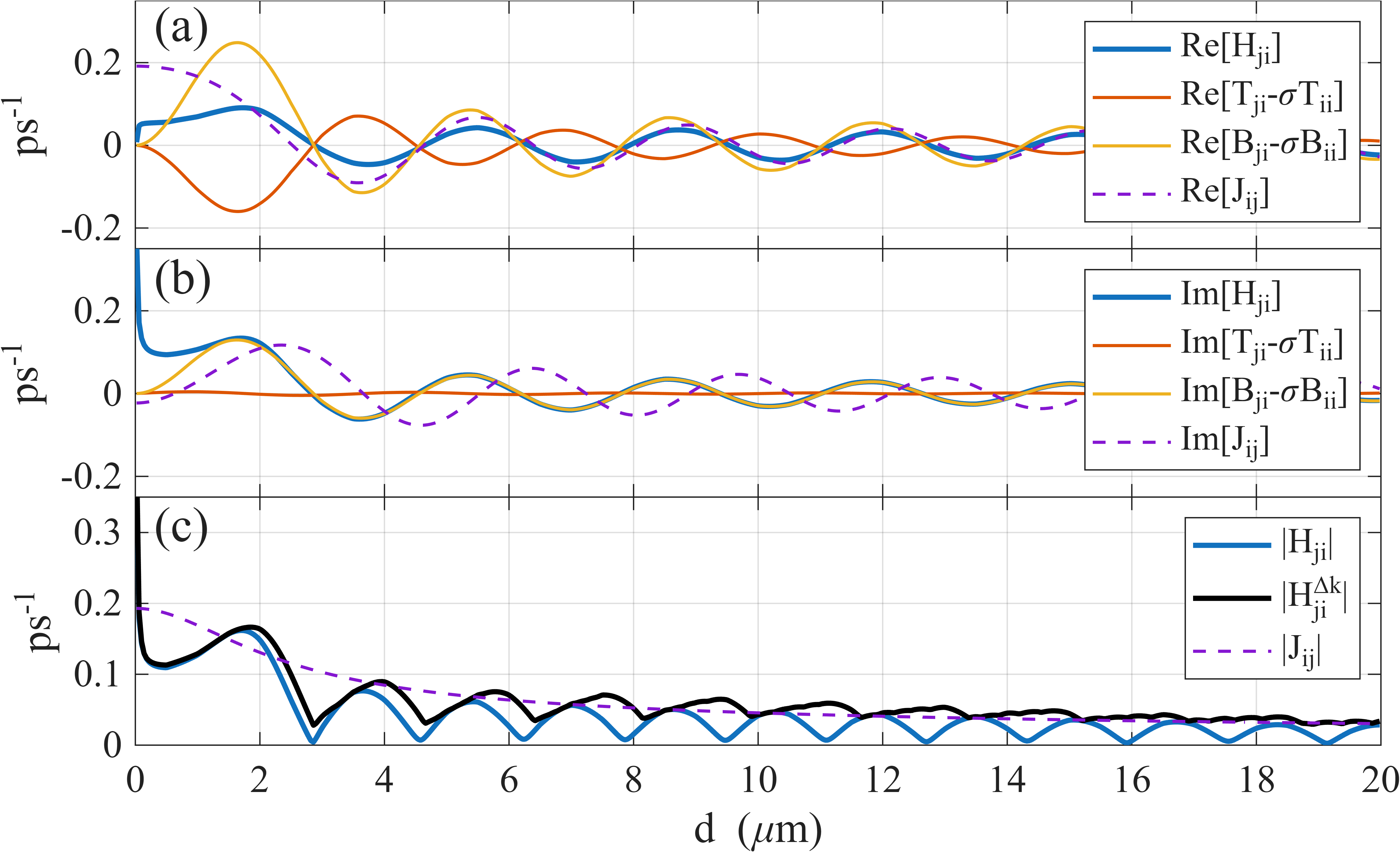}
    \caption{Real (a), imaginary (b) parts and absolute value (c) of overlap coefficients from cross term of~\eqref{eq:projected}. Dash line represent analytical approximation~\eqref{eq.analytJij}. Black solid line in (c) represents coupling in case maximum gain is chose within $\Delta k=0.2\ \mu m^{-1}$.}
    \label{FigsS7}
\end{figure}
Rewriting eq.~\eqref{eq:projected} in compact form
\begin{equation}
    \dot{c_i}=H_{ii}c_i+H_{ji}c_j-iQ_i|c_i|^2c_i
    \label{eq.simple}
\end{equation}
we can separate self-driving term $H_{ii}$ and cross-interaction term $H_{ji}$. Diagonal term governs dominant frequency and gain-loss balance coming from the interaction of the condensate and it's reservoir. Cross-term governs interaction with neighboring condensate and it's reservoir and overall additional blueshift, gain and parity of the final mode. As one can see from Figure~\ref{FigsS7} $H_{ij}$ consists of several contributions, each of them playing a role. Shape of $H_{ij}(d)$ only partially follows analytical approximation introduced in \cite{sm-Topfer_ComPhys2020}
\begin{equation}
    J_{ij}(k,d)=A_0|H_0(\theta(k,d))|e^{i\theta(k,d)}
    \label{eq.analytJij}
\end{equation}
where $\theta(k,d)=\int_0^d k(r)dr=k^2/l \log(\cosh(ld/k))$ is phase delay accumulated by wave traveling between two pump spots introduced in \cite{sm-lagoudakis2017polariton}. Difference between imaginary components of $H_{ii}$ and $J_{ii}$ as well as lower overall magnitude of coupling suggests that current two-mode projection is missing some vital components, given early demonstrated success of fully periodic coupling. 

By analyzing imaginary and real parts of kinetic $T_{ij}$ and reservoir $B_{ij}$ overlaps one can see following:

\noindent\emph{First}, that their real parts are almost purely opposite in sign. Given that positive/negative real part of $H_{ji}$ is supporting growth of even/odd parity mode in~\eqref{eq.simple}, calculations demonstrate offset in formation of the first antiferromagnetic mode brought by reservoir slowdown of phase propagation speed. In contrast, in case of resonant pumping and zero $B$, kinetic term will dictate early formation of antiferromagnetic state. 

\noindent\emph{Second}, that real and imaginary parts of numerical overlaps oscillate almost simultaneously, creating zeros in magnitude of total coupling coefficient. Such behavior appears unphysical, since at particular distance and k-vector it would lead to non-interacting condensates. In real system finite width of k-vector allows system to choose the best coupling within linewidth, the effect that can't be replicated in pure two-mode system. If we visualize such case, where at each separation distance oscillator chooses k-vector supporting strongest gain, effective coupling coefficient $H_{ij}^{\Delta k}$ will look similar to $J_{ij}$ at high separations, as seen on Fig.\ref{FigsS7} (c).

In order to proceed further, we first assume
\begin{equation}
    \sigma T_{ij}\ll T_{ii},\,\,\sigma B_{ij}\ll B_{ii},\,\,H_{ij}(k,d)\approx J_{ij}(k,d)
\end{equation}
Therefore, we neglect explicit non-orthogonality in $H_{ii}$, then, adopting assumption of Hankel-like tails of $\varphi(r)$, we approximate full coupling term $H_{ij}$. This approximation, as shown previously, substantially shifts imaginary part of coupling, modifying additional blueshift. The reason for such assumption lies solely on experimental evidence, both from this study and from \cite{sm-Topfer_ComPhys2020}, suggesting that some missing from initial theory components are "recreated" by this artificial coupling. 

Second, rewriting the coupling in the frequency domain as $H_{ji}(w)=J_{ij}(k(w),d)$ around carrier frequency $w_0$,
\begin{multline}\label{eq:phase-expansion}
    k(\omega)d=\\=k_0d+(\omega-\omega_0)\tau_g
    +\frac12 k''(\omega_0)d(\omega-\omega_0)^2+\cdots,
\end{multline}
where $\tau_g\equiv d/v_g$ and $v_g=(d\omega/dk)_{k_0}$ is the \emph{group velocity}. The group time-delay $\tau_g$ is the travel time of a slowly varying wave packet. It is not to be confused the phase-velocity time $d/v_p$. With the Fourier convention $e^{-i\omega t}$, multiplication by
$e^{+i\omega\tau_g}$ produces the delayed signal $c(t-\tau_g)$. Neglecting the quadratic and higher terms, as well as group velocity change across  in eq.~\eqref{eq:phase-expansion},
\begin{equation}\label{eq:delay-split-general}
    H_{ji}c_j(t)\longrightarrow |H_0^{(1)}(\theta(k,d))|e^{i[\theta(k,d)-\omega_0\tau_g]}c_j(t-\tau_g).
\end{equation}

The one-delay approximation is valid when $|k''(\omega_0)|d(\Delta\omega)^2\ll 1$ over the occupied bandwidth $\Delta\omega$. Otherwise, the coupling is a distributed memory kernel. Once again reader should note that this is an additional propagation approximation, not an identity of the instantaneous projection~\eqref{eq:ansatz}. Substituting eq.~\eqref{eq:delay-split-general} into~\eqref{eq.simple}, we obtain 
\begin{multline}
\label{eq.model2}
    \dot c_i=-i(T_{ii}+B_{ii}-i\gamma/2)c_i-iQ_i|c_i|^2c_i+\\+A_0|H_0^{(1)}(\theta(k,d))|e^{i[\theta(k,d)-\omega_0\tau_g]}c_j(t-\tau_g).
\end{multline}
Generally speaking, kinetic energy of outgoing wave $T_{ii}< \hbar k^2/2m$ since $\varphi(r)=|\varphi(r)|e^{i\theta(k,r)}\neq|\varphi(r)|e^{ikr}$ does not have linearly varying phase. It is easy to understand if we treat $B_{ii}$ as a measure of potential energy. In that frame, with energy conservation rule, we obtain
\begin{multline}
\label{eq.energy-conserv}
    E_0=\hbar \omega_0=\hbar^2k_0^2/2m=\\=\re(\hbar U_i(r=0))=\hbar T_{ii}+\hbar B_{ii}
\end{multline}
Setting $l=k_0/(\sqrt2 \sigma_p)$, where $\sigma_p=FWHM/\sqrt{8\ln2}$ of pump and reservoirs~\eqref{eq.energy-conserv} is a straightforward way to obtain $H_{ii}$ and $k$ in this simplified model. Numerical integration of $T_{ii}$ and $B_{ii}$ within simplified framework of non-decaying reservoirs demonstrated (\ref{FigsS8}) agreement of maximum potential energy conversion to outflow kinetic energy as a measure of $T_{ii}+B_{ii}$.

Set of equations~\eqref{eq.model2}\,~\eqref{eq:reservoirs2}, and~\eqref{eq.energy-conserv} we call Model 2. Model 2 still falls within framework of~\eqref{eq.simple} if we define $H_{ji}$ using \ref{eq:delay-split-general}. Comparison of those two models is given on \ref{FigsS9}.

In case of CW pump and to further analyze stationary states it is useful to further simplify~\eqref{eq.model2} and perform adiabatic elimination for reservoirs. For a short pulse of duration $\Delta t\ll(\Gamma_I+W)^{-1}$
and negligible initial inactive population,
\begin{equation}
    n_I^{(i)}\simeq\int_{\rm pulse}P_{\text{eff}}(t)\,dt
\end{equation}
immediately after the pulse. 

\begin{figure}[!htbp]
    \centering
    \includegraphics[width = 0.8\linewidth]{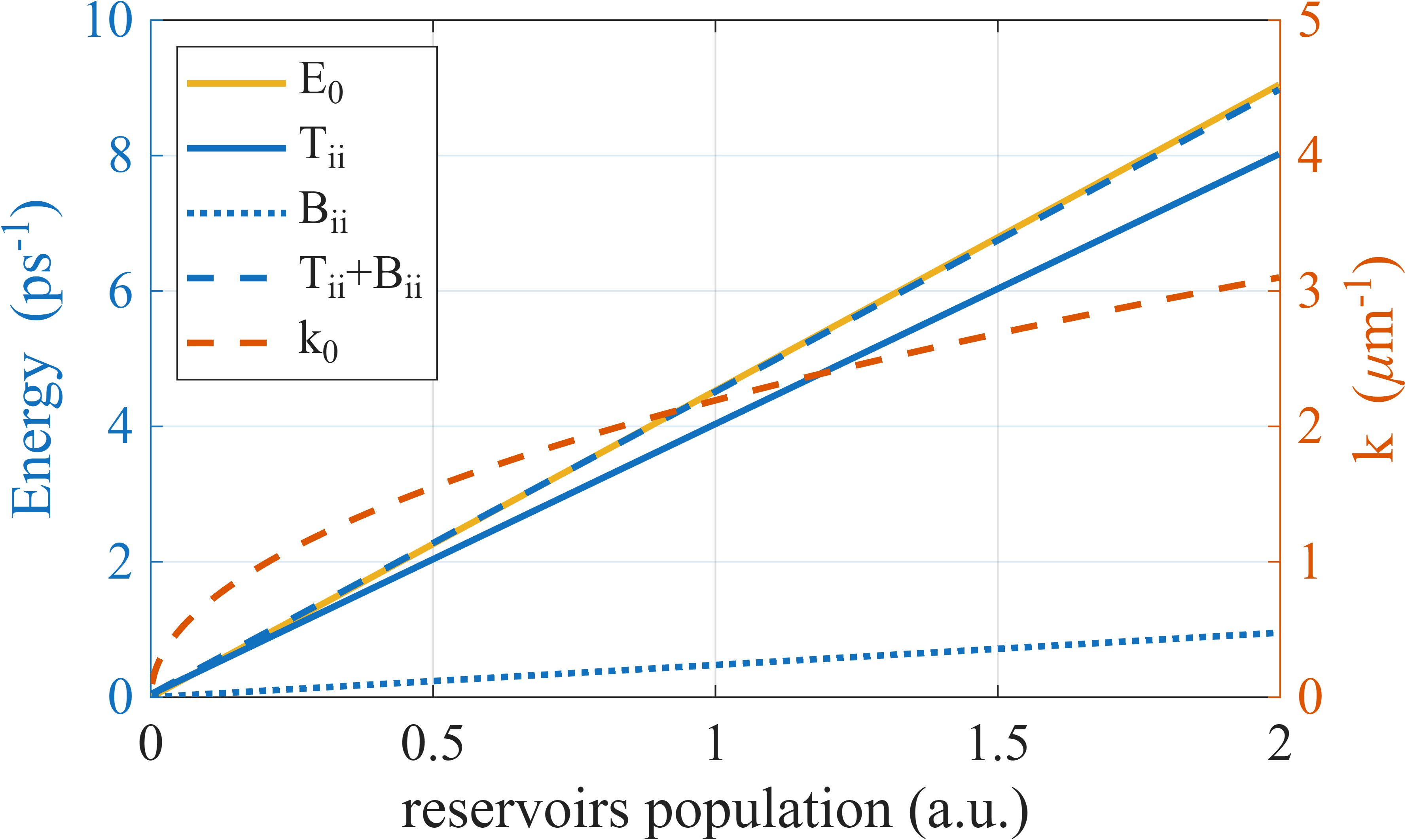}
    \caption{Total energy defined at the top population of potential (yellow line), kinetic self-overlap $T_{ii}$ (blue solid line), reservoir self-overlap $B_{ii}$ (blue dot line) and their sum (blue dash line), corresponding to $E_0$ k-vector (orange line) as a function of linearly increasing reservoir populations.}
    \label{FigsS8}
\end{figure}

For a rectangular pulse, this integral is $P_0\Delta t$. Defining $C_i=\int\varphi_i^*p_i(r)\varphi_id^2r$, we can write for the evolution of inactive reservoir,
\begin{equation}
    n_I^{(i)}(t)=P_0C_i\Delta te^{-(\Gamma_I+W)t}
\end{equation}
Neglecting rise time of active reservoir, we have
\begin{equation}
\begin{aligned}
    n_A^{(i)}(r,t)=&\frac{p_i(r)}{C_i}\frac{Wn_I^{(i)}(t)}{\Gamma_A+R|\Psi(r,t)|^2}\approx\\&\frac{p_i(r)}{C_i}\frac{Wn_I^{(i)}(t)}{\Gamma_A} \left(1-\frac{R|\Psi(r,t)|^2}{\Gamma_A}\right).
    \end{aligned}
\end{equation}
This requires fast active-reservoir response and $R|\Psi|^2\ll\Gamma_A$ in the contributing region.

With eq.~\eqref{eq:ggpe}, the spatial cubic coefficient is
\begin{equation}\label{eq:cubic-spatial}
q(\bm r,t)
=
\alpha
-
\left(G+\frac{iR}{2}\right)
\frac{RWn_I^{(i)}(r,t)}{\Gamma_A^2}.
\end{equation}
Once again we neglect cross-cubic terms retaining only
\begin{equation}
q_i
=
\widetilde Q_{iiii}
=
\int
\chi_i^*q\,|\varphi_i|^2\varphi_i\,d^2r.
\end{equation}
Thus, adiabatic elimination replaces the bare onsite coefficient $Q_i$ with the effective coefficient $q_i(t)$, which includes both polariton self-interaction and reservoir depletion. With the one-delay approximation, identical sites obey
\begin{equation}
\label{eq:LS}
{
\begin{aligned}
\dot c_i={}&
(\eta-i\nu)c_i
-(\mu-i\beta)|c_i|^2c_i
\\
&+
A_0|H_0^{(1)}(\theta(k,d))|e^{i[\theta(k,d)-\omega_0\tau_g]}c_j(t-\tau_g),\,\, j\ne i.
\end{aligned}
}
\end{equation}
The coefficients consistent with the full projection are
\begin{align}
\eta
&=
\re H_{ii},
&
\nu
&=
-\im H_{ii},
\label{eq:linear-coefficients}
\\
\mu
&=
-\im q_i,
&
\beta
&=
-\re q_i.
\label{eq:nonlinear-coefficients}
\end{align}
Onsite coefficients give:
\begin{align}
\label{eq:weighted-local-coefficients}
\eta
&\simeq
-\frac{\gamma_{eff}}{2}
+
\frac{RWn_I^{(i)}(t)}{2\Gamma_A},
\nonumber\\
\nu
&\simeq
T_{ii}
+
Gn_I^{(i)}
\left(
\frac{W}{\Gamma_A}+1
\right),
\nonumber\\
\mu
&\simeq
\frac{U_0R^2Wn_I^{(i)}(t)}{2\Gamma_A^2}
 ,
\nonumber\\
\beta
&\simeq
\left(\frac{GRWn_I^{(i)}}{\Gamma_A^2}
-\alpha\right) U_0.
\end{align}
Where $U_0=\int|\varphi_i(r)|^4d^2r\approx\int p_i|\varphi_i(r)|^4d^2r/C_i$ in current assumption. Effective loss $\gamma_{eff}=3\gamma$ is introduced to capture missed by two-mode projection spatial mode leakage (see \ref{app5b}). For one uncoupled oscillator, $c=ae^{i\varphi}$ gives
\begin{equation}
    \dot a=\eta a-\mu a^3,\qquad
    \dot\varphi=-\nu+\beta a^2.
\end{equation}
Thus, $\beta>0$ corresponds, with $c\propto e^{-i\Omega t}$,
to a density-induced reduction of the physical frequency. This model (Eq. \ref{eq:LS},\ref{eq:nonlinear-coefficients}) we will call Model 3 from now on.

\subsection{Early synchronization delay in coupled oscillators}

In order to estimate delay in formation of mutual coherence between two modes, obeying~\eqref{eq.simple}, let us first assume identical onsite coefficients $H_{11}=H_{22}=H_{ii}$ and reciprocal coupling $H_{12}=H_{21}=H_{ji}$. The two
amplitude equations are
\begin{align}
    \notag
    \dot c_1 &= H_{ii} c_1 + H_{ji}c_2, \\
    \dot c_2 &= H_{ii} c_2 + H_{ji}c_1.
\end{align}
With even and odd amplitudes, $c_{\pm}=(c_1\pm c_2)/\sqrt{2}$, we can combine these equations of motion and obtain
\begin{align}
\notag
    \dot c_{\pm}
    &= \frac{\dot c_1\pm\dot c_2}{\sqrt{2}} \\ \notag
    &= \frac{H_{ii}(c_1\pm c_2)+H_{ji}(c_2\pm c_1)}{\sqrt{2}} \\
    &= (H_{ii}\pm H_{ji})c_{\pm}
     \equiv \lambda_{\pm} c_{\pm} .
\end{align}
Then, derivatives of $|c_{\pm}|^2$ can be computed by using the fact that $\dot c_{\pm}=\lambda_{\pm} c_{\pm}$, which gives
\begin{align}
\notag
    \frac{d}{dt}|c_{\pm}|^2
    &= c_{\pm}^*\dot c_{\pm}+c_{\pm}\dot c_{\pm}^* \\ \notag
    &= (\lambda_{\pm}+\lambda_{\pm}^*)|c_{\pm}|^2 \\
    &= 2\re\lambda_{\pm}\,|c_{\pm}|^2.
\end{align}
Let us denote $N_{\pm}(t)=\langle |c_{\pm}(t)|^2\rangle$, where the average is
over the ensemble of realizations. If $H_{ii}(t)$ and $H_{ji}(t)$ are deterministic and common to all realizations, then we have
\begin{equation}
    \dot N_{\pm}
    =2\bigl(\re H_{ii}\pm\re H_{ji}\bigr)N_{\pm} .
\end{equation}
For $N_{\pm}>0$, we divide by $N_{\pm}$ and find
\begin{equation}
    \frac{d}{dt}\ln N_{\pm}=\frac{\dot N_{\pm}}{N_{\pm}}=2\re H_{ii}\pm2\re H_{ji}.
\end{equation}
Subtracting the odd-mode equation from the even-mode equation cancels
the common onsite growth rate. Integrating from $0$ to $t$ yields
\begin{align}
    \frac{d}{dt}\ln\frac{N_+}{N_-}
    &=4\re H_{ji}(t),\\
    \ln\frac{N_+(t)}{N_-(t)}
    &=\ln\frac{N_+(0)}{N_-(0)}
      +4\int_0^t\re H_{ji}(s)\,ds .
\end{align}
The normalized coherence between the two sites is defined as
\begin{equation}
    g_{12}^{(1)}(t)=\frac{\langle c_1^*(t)c_2(t)\rangle}{\sqrt{\langle|c_1(t)|^2\rangle\langle|c_2(t)|^2\rangle}}.
\end{equation}
Here we assume that the parity modes are initially uncorrelated, $\langle c_+^*(0)c_-(0)\rangle=0$. Their decoupled linear evolution preserves this condition. By definition, we obtain $\langle c_1^*c_2\rangle=(N_+-N_-)/{2}$ and $\langle|c_1|^2\rangle=\langle|c_2|^2\rangle=(N_++N_-)/{2}$. This means that $g_{12}^{(1)}$ equals the signed parity imbalance. Setting $R=N_+/N_-$ and using identity $\tanh x = (e^{2x}-1)/(e^{2x}+1)$, we find
\begin{equation}
    g_{12}^{(1)}
    =\frac{N_+-N_-}{N_++N_-}
    =\frac{R-1}{R+1}
    =\tanh\!\left(\frac12\ln R\right).
\end{equation}
Substituting the time-dependent population ratio gives us
\begin{equation}
    g_{12}^{(1)}(t)
    =\tanh\!\bigg[
        \frac12\ln\frac{N_+(0)}{N_-(0)}
        +2\int_0^t\re H_{21}(s)\,ds
      \bigg].
\end{equation}
For equal-intensity site seeds with independent uniformly random phases, the ensemble has $N_+(0)=N_-(0)>0$. Thus, we can write
\begin{equation}\label{eq:g1-time}
   g_{12}^{(1)}(t)=\tanh\!\left(2\int_0^t\re H_{21}(s)\,ds\right).
\end{equation}
Assuming that $g_{12}^{(1)}(0)=0$, we define the first hitting time $\Delta$ as the moment when $\left|g_{12}^{(1)}\right|=g^*$ with $0<g^*<1$. Inverting the expression~\eqref{eq:g1-time}, we obtain
\begin{equation}
    \left|\int_0^\Delta\re H_{21}(s)\,ds\right|
    =\frac12\operatorname{arctanh}(g^*).
\end{equation}
The absolute value is taken after integration because intervals of opposite differential gain can cancel. For constant nonzero $\re H_{21}$, the first hitting time is
\begin{equation}
    t_e=\frac{\operatorname{arctanh}(g^*)}{2\left|\re H_{21}\right|}.
\end{equation}
Since SL equations describe oscillators, who are already coupled through $H_{ij}$ term, it is natural to add initial wave travel time to the equation,
\begin{equation}
\label{eq.Delta_atan}
    \Delta_e=\tau+t_e=\frac{d}{v_g}+\frac{\operatorname{arctanh}(g^*)}{2\left|\re H_{21}\right|}.
\end{equation}
One can see that regardless of the way how cross-interaction term enters ~\eqref{eq.simple}, if it is result of two-mode projection, traveling modes or analytical function, equation~\eqref{eq.Delta_atan} provides timescale to estimate coupling delay.
Additional phase component of noise present in simulation or experiment will decrease maximum achievable $g_1$ and slow down coherence accumulation. Here, we assume that effect of noise is uniform across all parameters and separation distances and manifest itself in $g^*$ from simulation larger than $g_1$ from experiment at corresponding time, making it fitting parameter to experimental noise $g^*\approx0.5$.

\subsection{Numerical verification}
\label{app5b}

Numerical simulation of eq.~\eqref{eq:LS} with parameters from sec.~\ref{app1} provides the qualitative agreement with the measured emission energies (Fig.~\ref{FigsS9}). The positions of the even and odd modes coincide with the positive and negative regions of $\re(H_{ij,\text{eff}})$, respectively. Effective coupling extracted from simulation is defined as
\begin{equation}
    H_{ij,\text{eff}}=\frac{\int\langle c_j^*F_{ij} \rangle dt}{\int\langle |c_j|^2 \rangle dt}
\end{equation}
where $F_{ij}$ is linear coupling force on the right side of equation \ref{eq.simple} for $\dot c_i$. It may include delay term in case of Model 2 or 3.
Aperiodic structure of closely positioned condensates is attributed to non-linearity of the propagated phase and well-captured by all models. Despite containing full set of overlap integrals, Model 1 fails to accurately represent modal structure and shape of spectral lines. Delay-inclusive models 2 and 3 are better in this regard, which suggests that artificial introduction of delay mode is able to compensate some intrinsic two-mode model limitations.

\begin{figure*}[t]
  \centering
    \includegraphics[width = \textwidth]{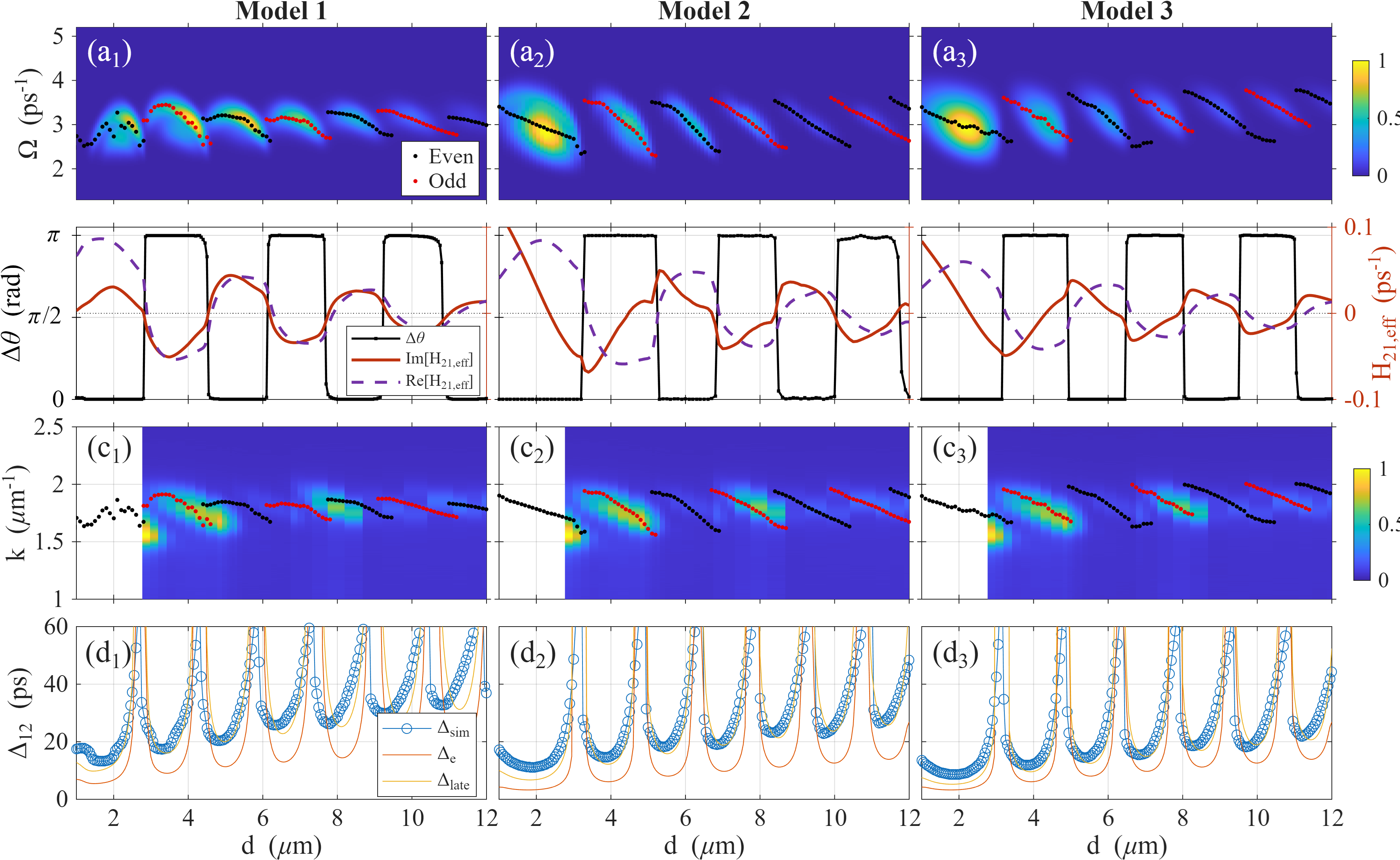}
    \caption{Simulated spectra (a) with black and red dots corresponding to odd and even parity respectively, occupying at least 10\% of total PL at given distance. PL-weighted phase difference $\Delta \theta$ and $H_{12,eff}$ (b). Experimental k-vector dependence on separation distance for dyad (c) with superimposed and black dots corresponding to positions of simulated modes. Simulated (d) $\Delta_{sim}$ (blue circles) and calculated using \ref{eq.Delta_atan} $\Delta_{e}$ (orange line) for $g^*=0.5$ and $\Delta_{late}$ from \ref{eq.Delta_lambert} (yellow line) for $g_*=0.8$. Simulations are averaged across 100 independent noise realizations.}
\label{FigsS9}
\end{figure*}
The only parameter different from 2DGPE simulations is loss rate $\gamma$. While studying stationary waves, that obtain gain from reservoirs, eliminating spatial degree of freedom also eliminate additional loss mechanism - outflow of particles away from the gain region. By using polar coordinates $\psi(r,t)=\sqrt{\rho(r,t)}e^{i\theta(r,t)}$ it is possible to obtain relation for an additional radial outflow losses
\begin{equation}
    \gamma_o=\frac{2\hbar}{m}\frac{\delta k(r)}{\delta r}_{r=0} 
\end{equation}
Using analytical $k(l,r)$ and $l\approx k_0/(\sqrt{2}\sigma)$ from energy conservation (see Fig.\ref{FigsS7}) we obtained $\gamma_0\approx2.6 \ ps^{-1}$, which is around 14 times higher than radiative $\gamma$. In two-mode model, however, gain and loss are acting on the total wave profile, which is in turn used to determine coupling. Such duality is making direct summation of $\gamma+\gamma_0$ in our system look unreasonable. We used $\gamma_{eff}=(\gamma+\gamma_0)\approx3\gamma$ as a new fitted loss rate, accounting for spatial loss in our simulations, to match corresponding to 2DGPE k-vector and delay in PL formation for given pump power. Amplitude of artificial coupling $|H_0^{(1)}|$ is taken to fit amplitude of genuine $H_{ji}$ (see comparison at Fig.\ref{FigsS7}) and equal to 0.16 $ps^{-1}$. Peak pump power $P_0=318\ \mu m^{-2}\text{ ps}^{-1}$

\subsection{Linear stability of synchronized dyad state}\label{app5d}

Now let us analyze perturbations in the vicinity of a synchronized state. We write perturbations in the parity-aligned rotating frame as
\begin{equation}\label{eq:small-perturb}
    c_i(t)=\sigma_ie^{-i\Omega t}[A+u_i(t)], \quad \sigma_1=1,\quad\sigma_2=s.
\end{equation}
It is convenient to define following quantities,
\begin{equation}\label{eq:lambda-K}
    \lambda=(\mu-i\beta)A^2,\quad\mathcal{K}=sJe^{i\Phi}=P-i Q.
\end{equation}
Linearization in the vicinity of synchronized state defines the dynamics of perturbations,
\begin{equation}\label{eq:linearized}
    \dot u_i=-(\lambda+\mathcal{K})u_i-\lambda u_i^*+\mathcal{K} u_j(t-\tau).
\end{equation}
We again use $u_{\pm}=(u_1\pm u_2)/2$ and in these variables equations are decoupled,
\begin{align}\label{eq:sectors}
    \dot u_\varepsilon=-(\lambda+\mathcal{K})&u_\varepsilon
    -\lambda u_\varepsilon^*+\varepsilon\mathcal{K} u_\varepsilon(t-\tau),\\\notag \varepsilon=+1\ &(u_+),\quad -1\ (u_-).
\end{align}
The \emph{longitudinal} perturbation $u_{+}$ changes the common amplitude and phase. It contains the neutral Goldstone mode with $\Lambda=0$, which is associated with an arbitrary common phase. In contrast, the \emph{transverse} perturbation $u_{-}$ governs the relative amplitude and phase, so it can affect synchronization and the corresponding Lyapunov exponent provides the synchronization time-scale.

Representing modes as $u_\varepsilon=Ue^{\Lambda t}$, we treat $u$ and $u^*$ as independent variables and define
\begin{equation}
    g_\varepsilon(\Lambda)=1-\varepsilon e^{-\Lambda\tau}.
\end{equation}
The analytic characteristic equation is
\begin{equation}\label{eq:characteristic-determinant}
  \begin{aligned}
    D_\varepsilon(\Lambda)
    &= \bigg[\Lambda+\lambda+\mathcal{K} g_\varepsilon(\Lambda)\bigg]
       \bigg[\Lambda+\lambda^*+\mathcal{K}^*g_\varepsilon(\Lambda)\bigg] \\
    &\quad - \lvert\lambda\rvert^2 = 0.
  \end{aligned}
\end{equation}
Equivalently, because $\mathcal{K}=P-i Q$,
\begin{equation}
{
  \begin{aligned}
    &\bigg[\Lambda+\mu A^2+Pg_\varepsilon(\Lambda)\bigg]^2
    + \bigg[\beta A^2+Qg_\varepsilon(\Lambda)\bigg]^2 \\
    &\qquad\qquad\qquad\qquad - (\mu^2+\beta^2)A^4 = 0.
  \end{aligned}
}
\label{eq:characteristic-PQ}
\end{equation}
Equations~\eqref{eq:characteristic-determinant}-\eqref{eq:characteristic-PQ} replace expressions that involve ordinary $\re M$ and $|M|^2$.  Such expressions are ambiguous for complex $\Lambda$, because $e^{-\Lambda\tau}$ is complex and the characteristic equation must remain analytic in $\Lambda$.

In the center of the selected plateau we have $Q=0$ and $P=J>0$.  In the transverse sector ($\varepsilon=-1$), Eq.~\eqref{eq:characteristic-PQ} factorizes into a relative-phase family and a relative-amplitude family:
\begin{align}
    \Lambda+P\left(1+e^{-\Lambda\tau}\right)&=0,\label{eq:phase-family}\\
    \Lambda+2\mu A^2+P\left(1+e^{-\Lambda\tau}\right)&=0.\label{eq:amplitude-family}
\end{align}
Their roots are
\begin{align}
    \Lambda_n^{(\text{ph})}&=-P+\frac{1}{\tau}
    W_n\left(-P\tau e^{P\tau}\right),\label{eq:Lambert-phase}\\
    \Lambda_n^{(\text{amp})}&=-(2\mu A^2+P)+\frac{1}{\tau}W_n\bigg[-P\tau e^{(2\mu A^2+P)\tau}\bigg],\label{eq:Lambert-amplitude}
\end{align}
where $W_n$ is branch $n$ of the Lambert $W$-function, defined by $W_n(z)e^{W_n(z)}=z$~\cite{sm-Corless1996}; this is the standard closed-form solution of a scalar linear delay-differential equation~\cite{sm-Asl2003}. Away from the plateau center, one should use the largest stable transverse root of Eq.\ref{eq:characteristic-PQ}.

Let $\Lambda_*$ be the transverse root with the largest real part. The locked state is transversely stable when $\re\Lambda_*<0$, and its asymptotic
\emph{synchronization time} is
\begin{equation}\label{eq:sync-time}
    {t_{\text{sync}}=-\frac{1}{\re\Lambda_*}.}
\end{equation}
Strictly speaking, the quantity $t_{\text{sync}}$ defines \emph{not} the time, but the \emph{time-scale}. In bifurcation theory, it is the well-known fact: we operate with asymptotic behavior, i.e. the proposed states are reached after an infinite time. Since the experimentally measured quantity is $g_1(t)$, we will estimate it. Under our assumptions on $c_{1,2},(t)$,eq.~\eqref{eq:small-perturb}, we can write
\begin{multline}
    1-g_1(t)=\\=\frac{1}{2A^2}\left(\langle|u_2-u_1|^2\rangle-|\langle u_2-u_1\rangle|^2\right)+O((u/A)^3),
\end{multline}
where angular brackets means the averaging over the initial conditions and this formula comes directly from the definition of $g_1$. When the transverse mode dominates, the difference $u_2-u_1$ can be estimated as $\sim e^{-(t-t_e)/t_{\text{sync}}}$. Collecting all the facts, we can approximate $g_1(t)$ behavior as
\begin{equation}\label{eq.hitting_t}
    g_1(t)\approx 1-\bigg[1-g_1(t_e)\bigg]e^{-2(t-t_e)/t_{\text{sync}}},
\end{equation}
where $t_e$ is the reference time. Considering all the above, we can write down the estimate time that is need to reach target coherence $g_*>g_1(t_e)=g^*$,
\begin{multline}
\label{eq.Delta_lambert}
    \Delta _{late}=\tau+t_e+t_{late}\approx\\ \approx \frac{d}{v_g} + \frac{\text{atanh}(g^*)}{2|\re H_{21}|}+\frac{t_{\text{sync}}}{2}\ln\frac{1-g^*}{1-g_*}.
\end{multline}
In the above equation $t_e$  denotes the moment where two-mode projection \ref{eq:ansatz} and consequent dominant mode \ref{eq:small-perturb} emerges with sufficient $g^*>0$. Time to reach initial synchronized state can be estimated using \ref{eq.Delta_atan} and combined with \ref{eq.Delta_lambert} it is a viable tool to estimate stability and time to reach high values of mutual coherence. 

\subsection{Semi-analytical model for an arbitrary graph}\label{app5e}


We start again from the delay-coupled Stuart--Landau system, Eq.~\eqref{eq:LS}, written for a pair of sites and expand it to the case of N spots with distance $d_{ij}$ between spots:
\begin{multline}
\dot c_i=
(\eta-i\nu)c_i
-(\mu-i\beta)|c_i|^2c_i+
\\+
\sum_{j}^N|J_{ij}|e^{i[\theta(k,d_{ij})-\omega_0\tau_{ij}]}c_j(t-\tau_{ij}),\,\,j\ne i.
\end{multline}
Write $|J_{ij}|=A_0|H_0^{(1)}(\theta(k,d_{ij}))|$, $c_i = r_i e^{i\phi_i}$. Then $\dot{c}_i = (\dot{r}_i + i r_i \dot{\phi}_i) e^{i\phi_i}$. Substituting into Eq.~\eqref{eq:LS} and dividing by $e^{i\phi_i}$ gives
\begin{multline}\label{eq:polar}
    \dot{r}_i + i r_i \dot{\phi}_i= (\eta - i\nu)r_i - (\mu - i\beta)r_i^3
\\+\sum_{j=1}^N|J_{ij}| r_j(t-\tau_{ij}) e^{i(\phi_j(t-\tau_{ij})-\phi_i+\theta(k,d_{ij})-\omega_0\tau_{ij})}. 
\end{multline}
Let us denote $\theta_{ij}=\theta(k,d_{ij})$, $\Theta_{ij}=\theta_{ij}-\omega_0\tau_{ij}$ and $t'_{ij}=t-\tau_{ij}$. Then, equating real and imaginary parts of~\eqref{eq:polar}, we obtain coupled equations for amplitude and phase,
\begin{multline}\label{eq:amp-eq}
    \dot{r}_i = \eta r_i - \mu r_i^3 + \\ + \sum_{j=1}^N|J_{ij}|r_j(t'_{ij})\cos\left(\phi_j(t'_{ij})-\phi_i+\Theta_{ij}\right),
\end{multline}
\begin{multline}\label{eq:phase-eq}
    r_i\dot{\phi}_i=-\nu r_i+\beta r_i^3 + \\ + \sum_{j=1}^N|J_{ij}| r_j(t'_{ij}) \sin\!\left(\phi_j(t'_{ij})-\phi_i+\Theta_{ij}\right).
\end{multline}
Phase reduction means that we can neglect amplitude-phase coupling in the lowest order and set $r_i\equiv r_0=\sqrt{\eta/\mu}$. The last equality means that we have reached the limit cycle and we neglect amplitude fluctuations, i.e. $\dot{r}_i=0$. The interaction term in Eq.~\eqref{eq:amp-eq} is of order $A_0|H_0^{(1)}(\theta(k,d))|$ and can cause small amplitude variations, that can lead to phase feedback. However, for the leading order dynamics, we can still set $r_i = r_0$ and $r_j(t-\tau)=r_0$. This simplifies eq.~\eqref{eq:phase-eq} as follows,
\begin{multline}\label{eq:Adler-delayed}
    \dot{\phi}_i = -\nu + \beta r_0^2 + \\ + \sum_{j=1}^N|J_{ij}| \sin\left(\phi_j(t'_{ij})-\phi_i(t)+\Theta_{ij}\right).
\end{multline}
It is straightforward to notice that eq.~\eqref{eq:Adler-delayed} represents the delayed version of Adler equation for phase difference. This derivation clarifies that we have interaction between phases described by the sine function of phase difference with delay and phase shift and this interaction is weighted by the Hankel function.

Transferring this setting to the $N$-site model, we can write down the delayed version of Kuramoto-Sakaguchi model (cf.~\cite{sm-Yeung1999} and~\cite{sm-Earl2003}),

\begin{multline}\label{eq:kuramoto}
    \dot{\phi}_i =\\= -\omega_{free} + \sum_{j=1}^{N}|J_{ij}|\sin\left(\phi_j(t'_{ij})-\phi_i(t)+\Theta_{ij}\right).
\end{multline}
Here $d_{ij}$ denotes distance between $i$-th and $j$-th sites, $\omega_{free}=\nu -\beta r_0^2$. We also imply that interaction is pairwise, i.e. we can neglect all other contributions: $i$-th interacts only with $j$-th.
The ansatz for the locked state of physical frequency $\Omega$ is $\phi_i(t)=-\Omega t+\Phi_i+\delta\phi_i(t)$, where $\Phi_i$ is stationary phase offset at site i. Linearizing \ref{eq:kuramoto} then gives
\begin{equation}\label{eq:linphase}
    \delta\dot{\phi}_i(t) = \sum_{j\neq i} \kappa_{ij}\left[\delta\phi_j(t-\tau_{ij}) - \delta\phi_i(t)\right], 
\end{equation}
where $\kappa_{ij} =|J_{ij}|\cos(\Phi_j - \Phi_i + \theta_{ij}+(\Omega-\omega_0)\tau_{ij})$ are the real effective couplings evaluated at the locked state. Using $\delta\phi_i(t)=u_i\exp(\lambda t)$ with $u_i\in\mathbb{C}$, we first notice that delayed phase is simplified,
\begin{equation}\label{eq:delayed-term}
    \delta\phi_j(t-\tau_{ij}) = u_j e^{\lambda(t-\tau_{ij})} = u_j e^{\lambda t} e^{-\lambda \tau_{ij}}
\end{equation}
and its substitution to~\eqref{eq:linphase} gives us the characteristic equation,
\begin{equation}
    \lambda u_i= \sum_{j\neq i} \kappa_{ij} \left( u_j  e^{-\lambda \tau_{ij}} - u_i\right),
\end{equation}
where common factor $e^{\lambda t}\neq 0$ and we have canceled it. Next, rearranging the sum, we find
\begin{equation}\label{eq:expanded}
    \lambda u_i=  \sum_j \kappa_{ij} u_je^{-\lambda\tau_{ij}} - u_i \sum_j \kappa_{ij}. 
\end{equation}
The eq.~\eqref{eq:expanded} has the standard form: the second term can be written in terms of diagonal degree matrix $D_{\kappa}$,
\begin{equation}
    D = \operatorname{diag}\left( \sum_j \kappa_{1j}, \, \sum_j \kappa_{2j}, \, \dots, \, \sum_j \kappa_{Nj} \right). 
\end{equation}
and the first term can be treated as the effective adjacency matrix $K(\lambda)$
\begin{equation}
    K_{ij}(\lambda)= \begin{cases}
    \kappa_{ij}e^{-\lambda \tau_{ij}}, & i\neq j \\
    0, & i= j.
  \end{cases}
\end{equation}
In vector-matrix notation with $u=\left(u_1,\ldots, u_N\right)^T$, we can rewrite~\eqref{eq:expanded} as the eigenvalue problem for the delayed graph Laplacian,
\begin{equation}
    0 = \left[\lambda I+D-K(\lambda)\right]u.
\end{equation}
Non-trivial eigenvalues satisfy the secular equation of form
\begin{equation}\label{eq:det-delay-eq}
    \det\left[\lambda I+D-K(\lambda)\right]=0,
\end{equation}
where $I$ denotes the identity matrix of size $N\times N$. The eq.~\eqref{eq:det-delay-eq} is the starting point for analysis. There are several ways to handle with it. First of all, one can use Gershgorin theorem in order to bound eigenvalues $\lambda_m$ by entries of matrix~\cite{sm-choe2010controlling}. Second, in general case one can solve it numerically. Finally, for special cases we can obtain analytical estimates. For instance, consider a regular graph of degree $n$ and let $a_m$ be an eigenvalue of its adjacency matrix. Then, using $\tau_{ij}=\tau$ we can simply write down the expression for eigenvalues,
\begin{equation}
\label{eq.det}
    \lambda_m = \kappa \left( a_m e^{-\lambda_m\tau} - n \right)
\end{equation}
and again use the Lambert-W function,
\begin{equation}\label{eq:lambda-graph}
    \lambda_m = -n\kappa + \frac{1}{\tau} W_0\!\left( \kappa a_m \tau e^{n\kappa\tau} \right).
\end{equation}
The mode with $a_m=n$ yields the neutral global phase mode with $\lambda=0$. The physical decay of relative phase is governed by mode with $a_m=-1$ (for dyad and triangle cases), giving a finite decay rate. The corresponding synchronization time-scale is
\begin{equation}
    t_{\text{sync}} = -\frac{1}{\re (\lambda)} = \frac{1}{|\kappa| - \frac{1}{\tau} W_0\left(-|\kappa|\tau e^{|\kappa|\tau}\right)},
\end{equation}
for a dyad and 
\begin{equation}
    t_{\text{sync}} = -\frac{1}{\re (\lambda)} = \frac{1}{|2\kappa| - \frac{1}{\tau} W_0\left(-|\kappa|\tau e^{|2\kappa|\tau}\right)},
\end{equation}
for the ideal triangle. These are the only regular graphs with all-to-all polariton couplings realizable in the 2D plane. 
Applying the same transition to first hitting time as in Eq.\ref{eq.hitting_t} we obtain synchronization delay time $\Delta_{late}^{1N}=t_{sync}*c$, where $c=\ln\frac{1-g^*}{1-g_*}$ is in case of N-node graph a fitting parameter, set once using synchronization time for dyad. The reason is that early-time coherence formation is no longer possible to estimate, thus making time to reach $g^*$ unknown. Here, in parallel to dyad case present in \ref{app5d} we assume that total synchronization time is proportional to $t_{sync}$, thus making $c=1.7$ a constant. Agreement with experimental observations further solidifies our assumption.

The numerical solution of Eq.~\eqref{eq:det-delay-eq} for several geometries, including the triangle and the dyad, is shown in Fig.~\ref{fig9}. While the dyad and the triangle agree fully with the analytical formulae, displacing one node shifts the positions of the minima and in most cases, including the one probed experimentally, delays coherence formation (Fig.~\ref{fig9}(a)). Including chains of 3, 5 and 9 condensates and the corresponding triangular lattices reveals two phenomena. First, adding condensates narrows the range of separations over which locking is reached in a reasonable time, owing to the increased sensitivity of a large lattice to relative displacements. Second, there exist separations of optimal coupling at which locking is predicted to be much faster than reported in the main text, down to the level of the dyad. Although no such separation was found experimentally, it remains a prospect for future study. 

\begin{figure}
    \centering
    \includegraphics[width = \linewidth]{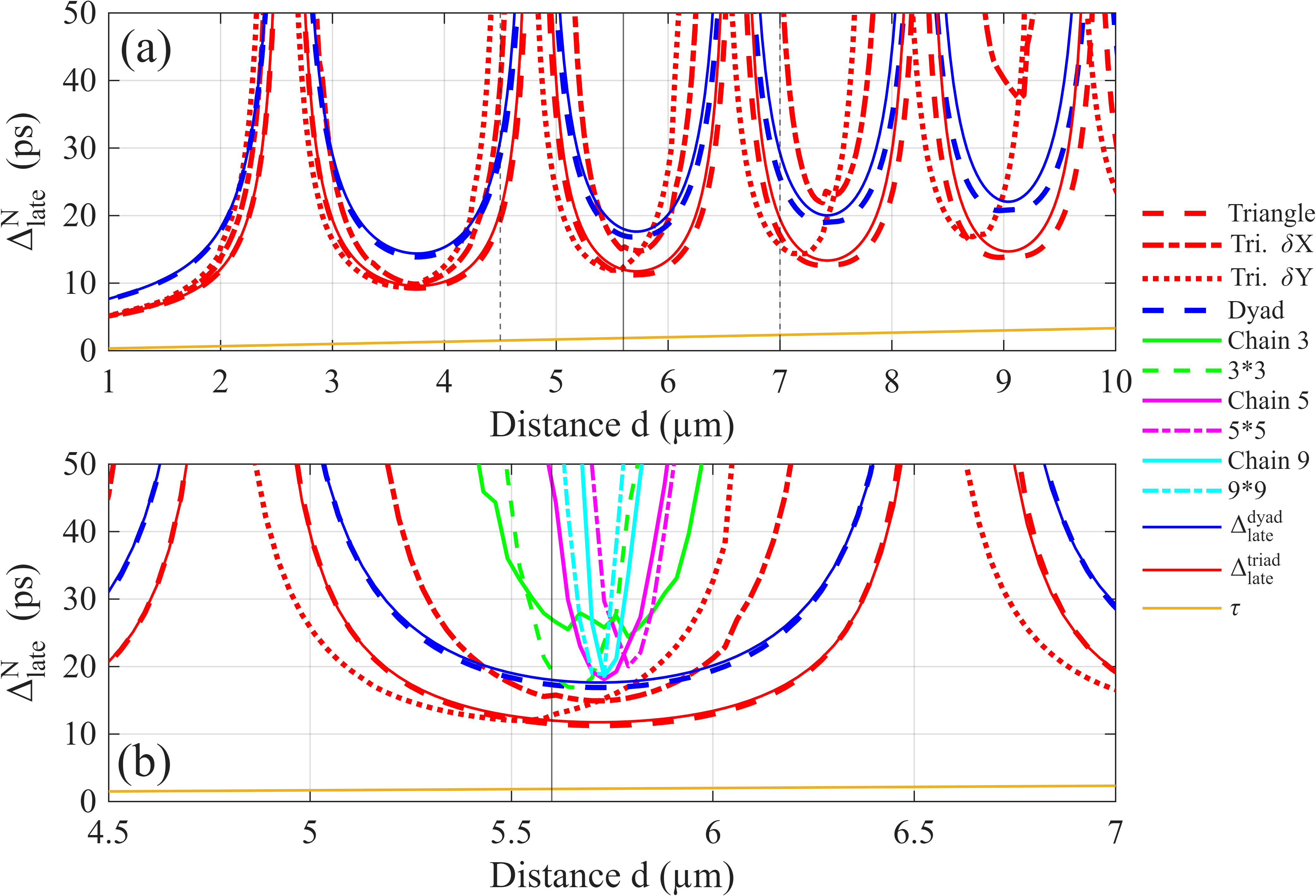}
    \caption{Comparison of synchronization time for dyad (blue solid line - analytics, blue dash - numerics), ideal triangle (red solid - analytics, red dash - numerics), distorted triangles in X or Y (a). Additional lines for chain 3 (green solid), 5 (violet) and 9 (cyan) with corresponding triangular lattices (dashed lines) (b). Black line at 5.6 $\mu m$ is reference to the experimental results presented in figure 3 of main text. Each line is calculated using 1000 independent realizations of $5\%$ position and node power noise.}
    \label{fig9}
\end{figure}

\begin{figure}[!htbp]
    \centering
    \includegraphics[width = \linewidth]{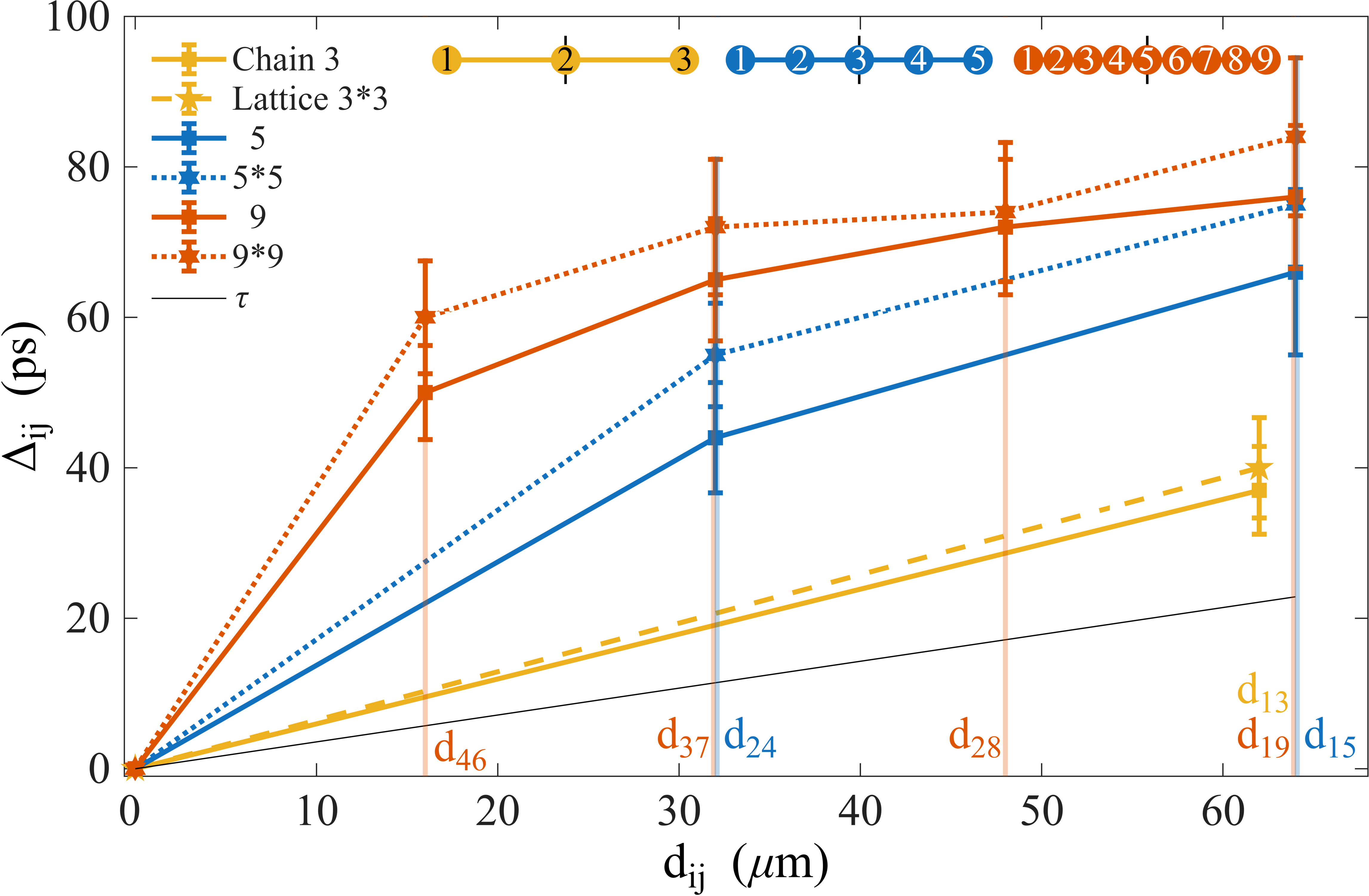}
    \caption{Synchronization delay $\Delta_{ij}$ as a function of the separation $d_{ij}$ between condensates $i$ and $j$ for chains of three, five and nine condensates, and triangular lattices of labeled sizes from GGPE simulations. Full length of chains are $\approx$ the same with lattice constant 31, 16, 8 $\mu m$ respectively. Zero correspond to time of self-interference $d_{ii}$. Error bars come from repetitive simulations with noise.}
    \label{fig11s}
\end{figure}
The results of the 2D GGPE simulations for the chosen geometries, presented in Fig.~\ref{fig11s}, show the same general ordering as the experiment (main-text Fig.~6) and as the numerical solution of Eq.~\eqref{eq:det-delay-eq}: additional intermediate condensates do not increase the synchronization speed of the array. Instead, they offset the coherence formation of the central part of the graph, after which the full structure reaches a coherent state shortly afterwards.

\section{Phase seeding} \label{app6}
To study the propagation of an elementary phase perturbation inside polariton arrays we introduced an additional pulsed resonant laser source at 856~nm. This source was split in two: one part seeded the CW-pumped condensate and the other interfered with the resulting emission. Averaging over many pulses ensures that only emission coherent with the seed pulse is resolved by the stabilized interferometry. The seed power was chosen below $0.01\,P_{\mathrm{thr}}$ to exclude distortion of the spectrum of the probed system. To increase the interference and seeding efficiency, the seed spectrum was carefully narrowed (Fig.~\ref{Figs55}(a,b)).
\begin{figure}[!htbp]
    \centering
    \includegraphics[width = \linewidth]{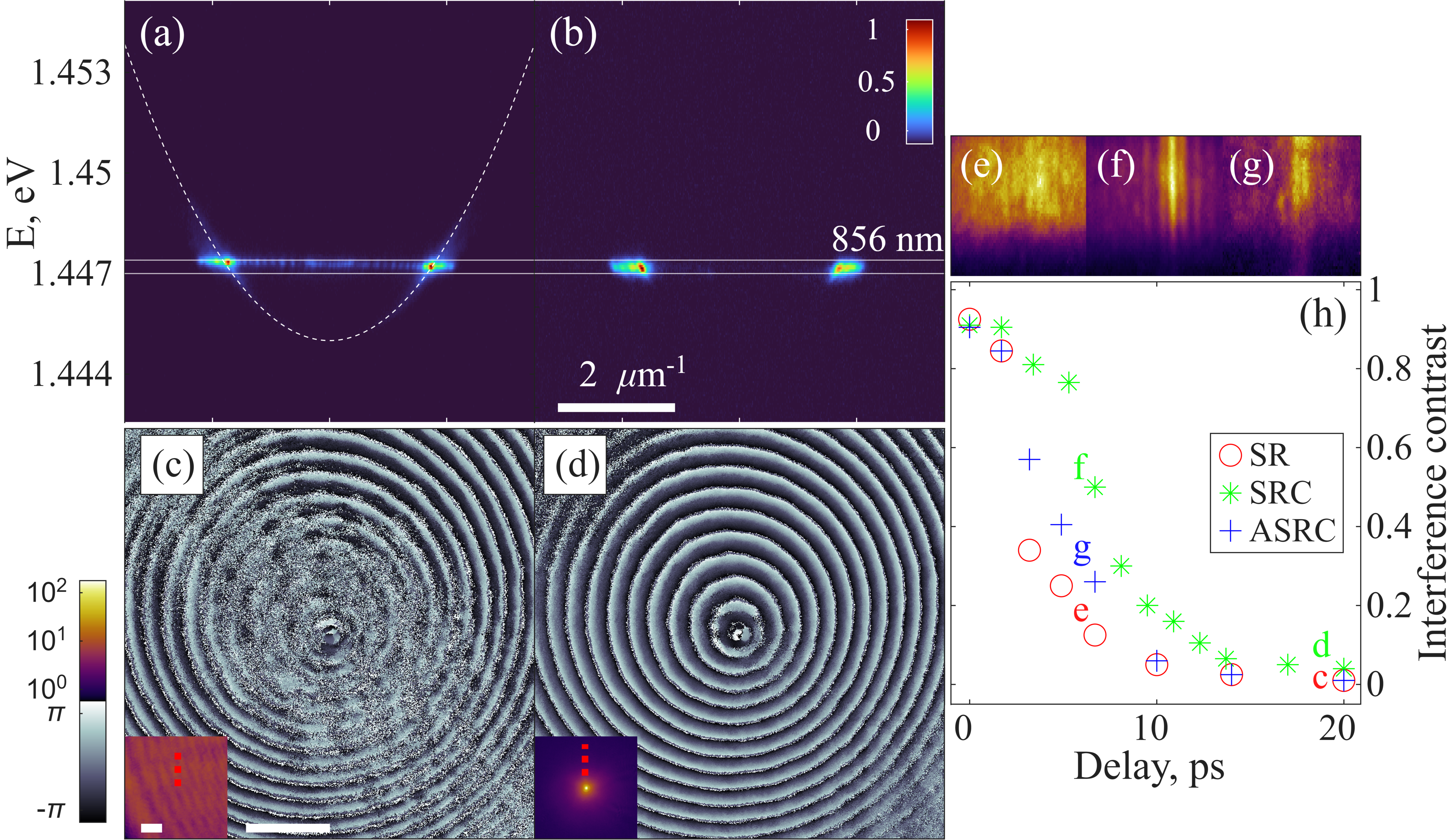}
    \caption{Spectrum of single gaussian condensate (a) and laser seed transmitted through microcavity (b) in linear scale. Phase resolved from interference of seed reflected from the sample and reference - SR without condensate (c) and seed injected in condensate with reference - SRC (d) at 20 ps delay. Example of SR (e), SRC (f) and asynchronized  (ASRC) (g) time-resolved interference at 7 ps delay. Coherence of signals at different delays from the seed arrival (h). Real space horizontal white bar is 10 $\mu m$.}
    \label{Figs55}
\end{figure}

For the phase-seeding results it is essential to establish that we record the coherent light of the seeded condensate and not merely the resonantly injected photons. To this end we measured the coherence of the seed alone and with the condensate present (Fig.~\ref{Figs55}(c,d)). In addition, AOM1 was used to separate the time at which the condensate is excited from the arrival of the seed, in which case the coherence decreases (Fig.~\ref{Figs55}(h)). Both results demonstrate that a seed pulse correctly coupled to the condensate produces a long-lived polariton population resonant with the laser, effectively switching the phase of the condensate from random in each realization to fixed with respect to the reference laser. The method allows direct observation of internal phase propagation in arrays of any coherently coupled emitters. Full examples of reconstructed phase maps are given in the Supplemental videos.

\section{Time-resolved coherence propagation in a dyad}\label{app7}
Stabilized interferometry of the seeded condensate is very robust against mechanical perturbations but is vulnerable to pump-laser instabilities. Such instabilities, usually negligible, become severe close to the centre of the ballistic condensate, where the population density is highest, because the CW-pumped emission illuminates the camera for orders of magnitude longer than the femtosecond reference interferes with the seeded phase. To resolve $g_1$ and the phase accurately at the centre of the condensate we therefore used the streak camera. In the streak image (Fig.~\ref{Figs6}(a)) the interference region can be filtered and separated from the unperturbed condensate PL, minimizing the effect of pump instability. Coherence extraction with this method requires a scan in one additional dimension (Fig.~\ref{Figs6}(b)) and is therefore more demanding, but it shows clearly that at early times the seeded condensate has $g_1$ close to 1 while the other condensate shows no coherence (Fig.~\ref{Figs6}(c)). Later scans show the classical propagation of the coherent wave from one condensate to the other, with a subsequent decay of $g_1$ at the first condensate under the influence of polariton waves arriving from the not-yet-synchronized neighbour. This measurement again highlights the classical mechanism of coherence transport in the simplest case of a coupled dyad. It yields a coherence propagation speed of $2.8\pm0.3~\mu$m/ps, in agreement with the theoretical prediction of  $3\pm0.3~\mu$m/ps. 
\begin{figure}[!htbp]
    \centering
    \includegraphics[width = \linewidth]{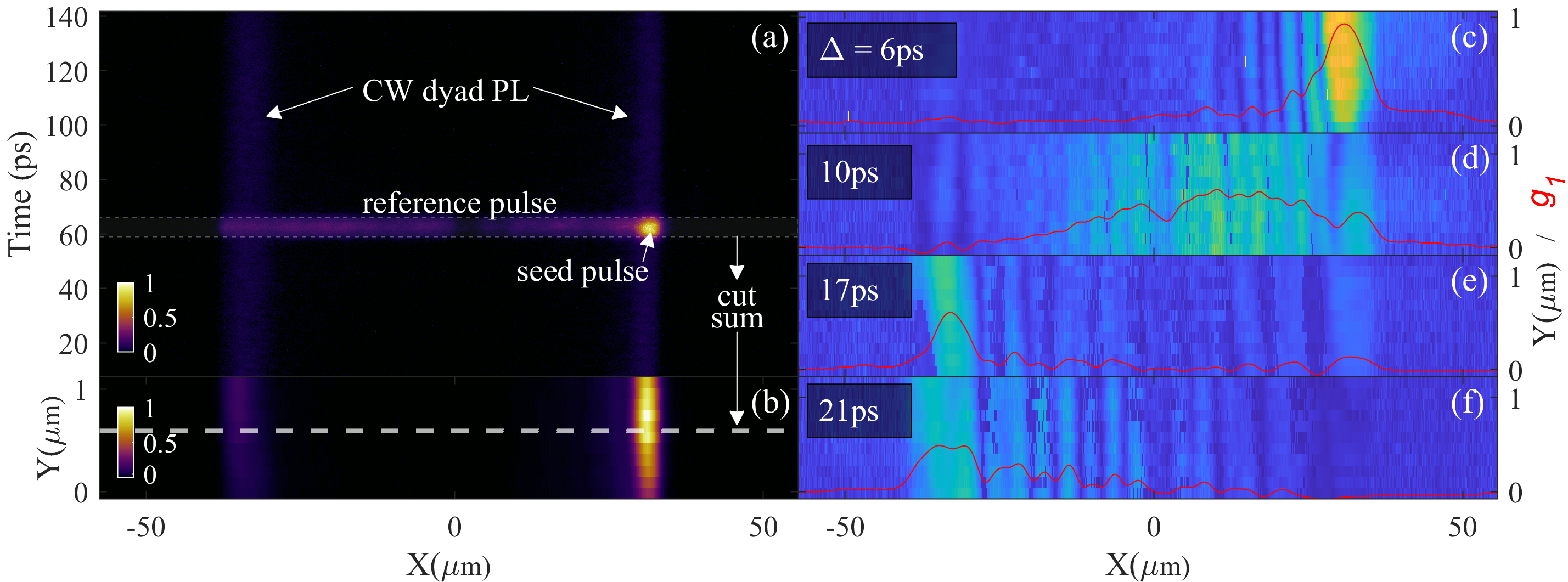}
    \caption{Time-resolved PL from condensates, excited nonresonantly and CW seeded with resonant pulse and interfered with reference pulse from the same laser (a). White region outline selected for further analysis data, which is used to reconstruct dyad real-space PL (b). Extracted $g_1$ maps for different $\Delta = T_{seed}-T_{reference}$ (c-f). Red line outlines averaged $g_1$.}
    \label{Figs6}
\end{figure}
In the same way, albeit less accurately, we determined the coherence-propagation delay and the group velocity for dyads of different separation (Fig.~\ref{Figs8}). The data show the expected linear dependence of the propagation delay on separation.
\begin{figure}[!htbp]
    \centering
    \includegraphics[width = 0.95\linewidth]{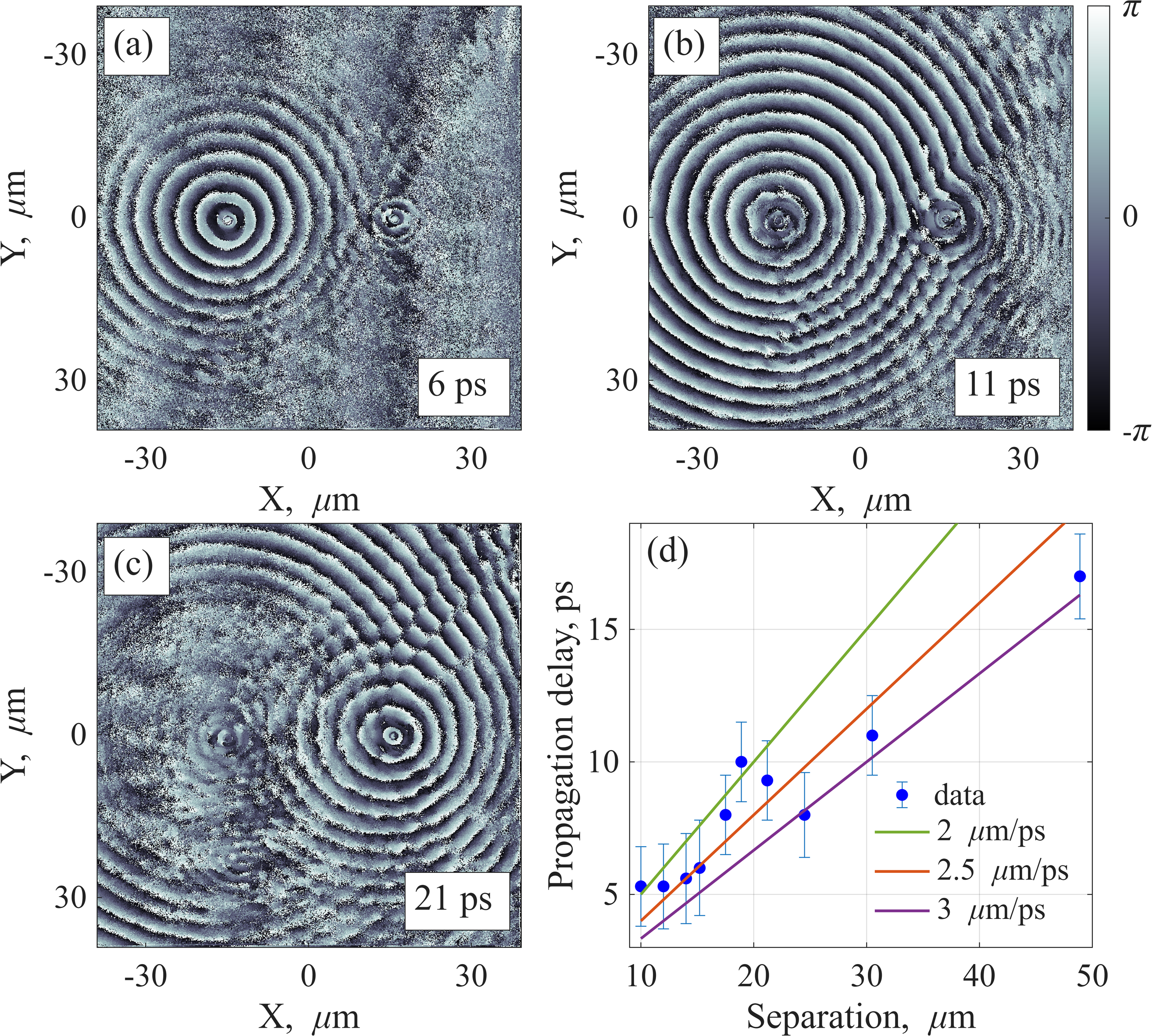}
    \caption{Phases extracted with stabilized interferometry from the condensate dyad, with left one seeded at time = 0 ps (a-c). Summary of information propagation speed for different dyad separations (d). }
    \label{Figs8}
\end{figure}

\endgroup
\end{document}